\documentclass[sigconf]{acmart}

\AtBeginDocument{%
  }

\copyrightyear{2026}
\acmYear{2026}
\setcopyright{rightsretained}
\acmConference[ICSE '26]{2026 IEEE/ACM 48th International Conference on Software Engineering}{April 12--18, 2026}{Rio de Janeiro, Brazil}
\acmBooktitle{2026 IEEE/ACM 48th International Conference on Software Engineering (ICSE '26), April 12--18, 2026, Rio de Janeiro, Brazil}
\acmPrice{}
\acmDOI{10.1145/3744916.3764538}
\acmISBN{979-8-4007-2025-3/26/04}

\newcommand{\tool}{\texttt{InterDroid}}
\usepackage{multirow}
\usepackage{epstopdf}
\usepackage{listings}
\usepackage{fancybox}
\usepackage{subcaption}
\usepackage{enumitem}

\usepackage{cleveref}

\newif\ifFirstMintedPart


\usepackage{soul}

\usepackage{listings}

\usepackage{array}
\usepackage{centernot}
\usepackage{xspace}
\usepackage{url}
\usepackage{verbatim}
\usepackage{bbding}
\usepackage{pifont}
\usepackage{amssymb}

\begin{document}


\title{Think Outside the Box: Automating Inter-App Functionality Testing via Memory Implanting and Reasoning}


\author{Mengzhuo Chen}
\authornote{Both authors contributed equally to this research.}
\authornote{Also With University of Chinese Academy of Sciences.}
\authornote{Also With State Key Laboratory of Complex System Modeling and Simulation Technology ISCAS.}
\email{chenmengzhuo23@mails.ucas.ac.cn}
\orcid{0009-0006-4397-750X}
\affiliation{%
  \institution{Institute of Software Chinese Academy of Sciences}
  \city{Beijing}
  \country{China}
}

\author{Zhe Liu}
\authornotemark[1]
\authornotemark[2]
\authornotemark[3]
\email{liuzhe181@mails.ucas.edu.cn}
\orcid{0000-0001-9709-8275}
\affiliation{%
  \institution{Institute of Software Chinese Academy of Sciences}
  \city{Beijing}
  \country{China}
}

\author{Chunyang Chen}
\email{chun-yang.chen@tum.de}
\orcid{0000-0003-2011-9618}
\affiliation{%
  \institution{Technical University of Munich}
  \city{Munich}
  \country{Germany}
}

\author{Junjie Wang}
\authornotemark[2]
\authornotemark[3]
\authornote{Corresponding author.}
\email{junjie@iscas.ac.cn}
\orcid{0000-0002-9941-6713}
\affiliation{%
  \institution{Institute of Software, Chinese Academy of Sciences}
  \city{Beijing}
  \country{China}
}

\author{Yangguang Xue}
\authornotemark[2]
\authornotemark[3]
\email{xueyangguang24@mails.ucas.ac.cn}
\orcid{0009-0002-5498-3922}
\affiliation{%
  \institution{Institute of Software Chinese Academy of Sciences}
  \city{Beijing}
  \country{China}
}

\author{Boyu Wu}
\authornotemark[2]
\email{boyu_wu2021@163.com}
\orcid{0009-0001-9285-3419}
\affiliation{%
  \institution{Institute of Software Chinese Academy of Sciences}
  \city{Beijing}
  \country{China}
}

\author{Libin Wu}
\authornotemark[2]
\authornotemark[3]
\email{libinwu@yeah.net}
\orcid{0009-0005-9853-4426}
\affiliation{%
  \institution{Institute of Software, Chinese Academy of Sciences}
  \city{Beijing}
  \country{China}
}

\author{Qing Wang}
\authornotemark[2]
\authornotemark[3]
\authornotemark[4]
\email{wq@iscas.ac.cn}
\orcid{0000-0002-2618-5694}
\affiliation{%
  \institution{Institute of Software, Chinese Academy of Sciences}
  \city{Beijing}
  \country{China}
}

\renewcommand{\shortauthors}{Chen et al.}

\begin{abstract}
Inter-app functionality requires multiple apps to collaborate to complete a functional task, which has become essential in modern software ecosystems. 
However, due to the dynamic updates and openness of modern apps, automated GUI testing based on predefined interaction models or trained on historical data is difficult to achieve inter-app testing.
The low fault tolerance and context-dependent characteristics of inter-app functionality paths, lead the LLM-based GUI testing to have UI semantic mapping ambiguity and irreversible operation generating problem.
To address these challenges, this paper proposes {\tool}, an automated GUI testing approach that enhances inter-app testing by implanting structured semantic knowledge into LLM's memory. {\tool} retrieves relevant historical inter-app interactions using a multimodal retrieval method that integrates visual and textual GUI information, significantly improving retrieval accuracy. 
Inspired by the research on memory implantation in cognitive psychology, we design a memory implanting mechanism: global memory presents inter-app paths in a conversational form, simulating prior testing experience, and local memory tracks real-time state transitions. 
Additionally, {\tool} proposes a testing monitor that dynamically tracks testing progress and detects deviations, ensuring comprehensive test execution. {\tool} is designed as an integrable module that activates upon detecting the transition of the app to another app, 
allowing existing automated GUI testing tools to continue seamlessly after inter-app testing is completed. We evaluate {\tool} on 100 inter-app functionalities across 63 apps, comparing it with state-of-the-art GUI testing baselines. {\tool} achieves up to 133\% improvement in page coverage, 124\% in action coverage, and 268\% in exact match accuracy over the best baseline. Furthermore, {\tool} detects 43 new crash bugs in real-world apps from Google Play, with 31 fixed and 12 confirmed by developers.
\end{abstract}



\maketitle

\section{Introduction}
\label{sec:Introduction}
\vspace{0.05in}
\textbf{\textit{``Memory is not a recording device; it's reconstructive and vulnerable to distortion and implantation.''}}
\\
\null\hfill   --- Elizabeth Loftus, TED Talk, 2013
\\
With the advancement of software development, modern applications are no longer standalone systems but are instead part of an interconnected software ecosystem. Many tasks require users to transition seamlessly between multiple apps, such as sharing images from a photo library on social media platforms, completing online purchases by redirecting to payment apps, verifying identity through third-party authentication services, editing documents stored in cloud storage through specialized editing tools, scheduling meetings through integrated calendar and communication apps, and booking hotels through map apps. These functionalities are referred to as inter-app functionalities, specifically referring to functionalities that involve two or more different apps coordinating and interacting to achieve specific user goals. They greatly expand the capability boundaries of apps, enabling them to collectively meet a broad range of user needs and ensure comprehensive task completion. According to our observations in Section \ref{sec_motivation}, 87.4\% of apps involve such inter-app functionalities. Thus, guaranteeing their reliability and correctness is crucial for maintaining overall software ecosystem stability.

\begin{figure}[htb]
\centering
\includegraphics[width=8.3cm]{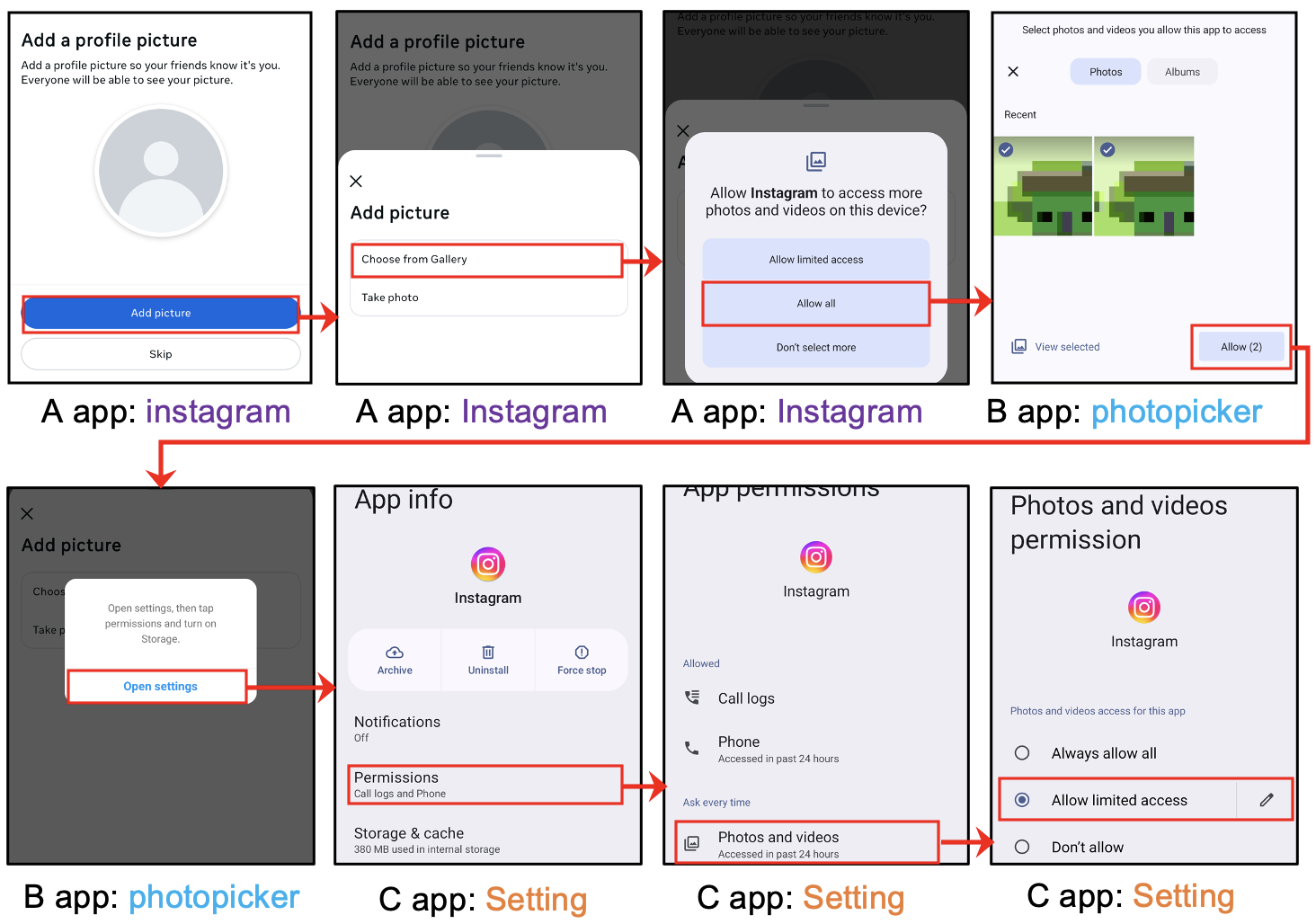}
\vspace{-0.1in}
\caption{Example of the cross-app functionality. }
\Description{Example of the cross-app functionality. }
\label{fig:example}
\end{figure}

Although inter-app functionality is both prevalent and essential, effectively testing such functionality poses unique challenges. Firstly, unlike single-app testing, apps in inter-app scenarios often update their GUIs or functionalities independently and asynchronously, making predefined scripts or fixed interaction patterns quickly obsolete. 
Secondly, inter-app interactions are inherently open-ended and unpredictable, influenced by user preferences, dynamic configurations, and the specific apps installed on user devices. Traditional GUI testing methods, whether random-based~\cite{Monkey, li2017droidbot, dong2020time}, model-based~\cite{su2017guided,cai2020fastbot,lv2022fastbot2,wang2020combodroid} and learning-based approaches~\cite{li2019humanoid,pan2020reinforcement} approach rely on pre-defined interaction models or large amounts of historical data for training, and assume a closed and relatively stable testing environment. However, the dynamic, context-sensitive, and personalization of inter-app functionality directly violates these assumptions, severely limiting the applicability of these GUI testing approaches in inter-app functionality scenarios.

The multimodal functionality and contextual reasoning ability of Large Language Models (LLMs) are expected to improve GUI testing. LLM-based testing can dynamically handle continually updated GUI without requiring static interaction patterns. However, general LLM-based GUI testing~\cite{liu2024make,liu2024vision,hu2024auitestagent} face limitations of \textit{semantic mapping ambiguity} and \textit{low fault tolerance} due to irreversible operation. (1) LLM-based GUI testing's reasoning depends on clear GUI and straightforward task semantics. However, in inter-app scenarios, once the original transitions to another app, the GUI elements often lack explicit semantic indicators related to the original task. As shown in Figure \ref{fig:example}, the tested function of App A is to add avatar images, but there is a potential step in App B providing access to images during the task completion process. App C `Setting' will have several semantically ambiguous buttons, from the perspective of the current state of App C, each button is equally reasonable.
Without explicit semantic associations, the LLM can't accurately determine which element aligns with the original task's intent, thus frequently leading to incorrect interactions. (2) Unlike single-app contexts, where incorrect operations can often be remedied by simple retries, inter-app interactions are typically one-way and non-reversible. An incorrect decision can divert the entire task path irreversibly into unintended or invalid states, preventing recovery or continuation of the intended path. Thus, accurate decision-making at each step is crucial, as the cost of a single error is disproportionately high compared to single-app testing. Fundamentally, these limitations arise because existing LLM-based testing methods operate solely based on immediate perceptual understanding (the current GUI screenshots) combined with general-purpose reasoning capabilities, without considering the specialized knowledge involved in the interactions between multiple apps.
Therefore, this paper focuses on how to implant the knowledge of inter-app semantic context into LLM-driven interactions, enabling LLM to better infer correct interactions between multiple apps.

Inspired by memory theories emphasizing that memories can be implanted and reconstructed~\cite{loftus1988memory,garry1996imagination,loftus1997creating,loftus1989misinformation,loftus1979malleability}, we propose {\tool}, implanting
realistic conversational memory into the LLM's memory, which closely resembles the LLM's natural interaction memory.
According to our observations in Section \ref{sec_motivation}, inter-app functionalities of the same category often share similar business logic. Specifically, {\tool} uses a multimodal retrieval method to retrieve the most relevant past interactions, which integrates visual and textual GUI information into embeddings, significantly improving retrieval accuracy. Most importantly, we not only provide static knowledge, but also create evolving history by combining two mechanisms: (1) \textit{global memory}, which structures the inter-app interaction path of the knowledge base into a conversational form, making the LLM thinks that it has just tested a similar functionality, providing LLMs a global understanding of typical inter-app scenarios; and (2) \textit{local memory}, capturing real-time context and state transitions during ongoing test executions. This synergy allows LLMs to identify correct GUI widgets even in scenarios lacking explicit semantic indicators and mitigate the high-risk, irreversible decision errors typical in inter-app interactions.
Finally, we also design a testing monitor that dynamically tracks the progress of testing. By continuously comparing the visual and textual information of the current test path with entries in the inter-app functional knowledge base, the monitor can determine whether the test has been completed or if unexpected deviations have occurred.
Moreover, {\tool} is designed as an integrable enhancement module. When an existing automated GUI testing tool detects an app change, it seamlessly activates our {\tool}. After completing inter-app functionality testing and reliably returning to the originating app by {\tool}, the automated GUI testing tool will continue the testing process. This ensures completeness in testing paths, significantly reducing irreversible errors, enhancing defect detection capabilities, and guaranteeing the overall stability of inter-app functionalities.

We evaluate the effectiveness of {\tool} on 100 inter-app functionalities of 63 apps. Compared with common-used and state-of-the-art GUI testing baselines, {\tool} can achieve more than 133\% page coverage, 124\% action coverage and 268\% exact match accuracy compared with the best baseline, resulting in 0.84 average page coverage, 0.85 average action coverage and 0.70 exact match accuracy. To further understand the role of each sub-module of the approach, we conduct ablation experiments to further demonstrate its effectiveness.
We also evaluate the usefulness of {\tool} by detecting unseen crash bugs in real-world apps from Google Play. 
Among 180 apps, {\tool} detects 43 new crash bugs with 31 of them being fixed, and 12 of them being confirmed by developers (none of them rejected).

The contributions of this paper are as follows:
\begin{itemize}
\item This is the first work to conduct an investigation of inter-app functionality in real-world mobile apps. We develop the first dataset of inter-app functionality with that kind of bugs and release it for follow-up studies.
\item The inter-app functionality-aware automated
testing path generation approach {\tool}\footnote{We release the source code, dataset, and experimental results on our website \url{https://github.com/rooob-afk/InterDroid}. \label{github}} that 
implant the functionality interaction into LLM's Memory, enhancing LLM's understanding and reasoning ability of functions, and generating testing paths that conform to business logic.

\item We construct an inter-app functionality knowledge base with 150 inter-app functionalities of 89 apps. We also design an inter-app functionality benchmark with 100 inter-app functionality of 63 mobile apps. Effectiveness and usefulness evaluation of the {\tool} in real-world apps with practical bugs detected and confirmed (Section \ref{sec_results}).
\end{itemize}

\begin{figure*}[t]
\centering
\vspace{0.1in}
\includegraphics[width=17.7cm]{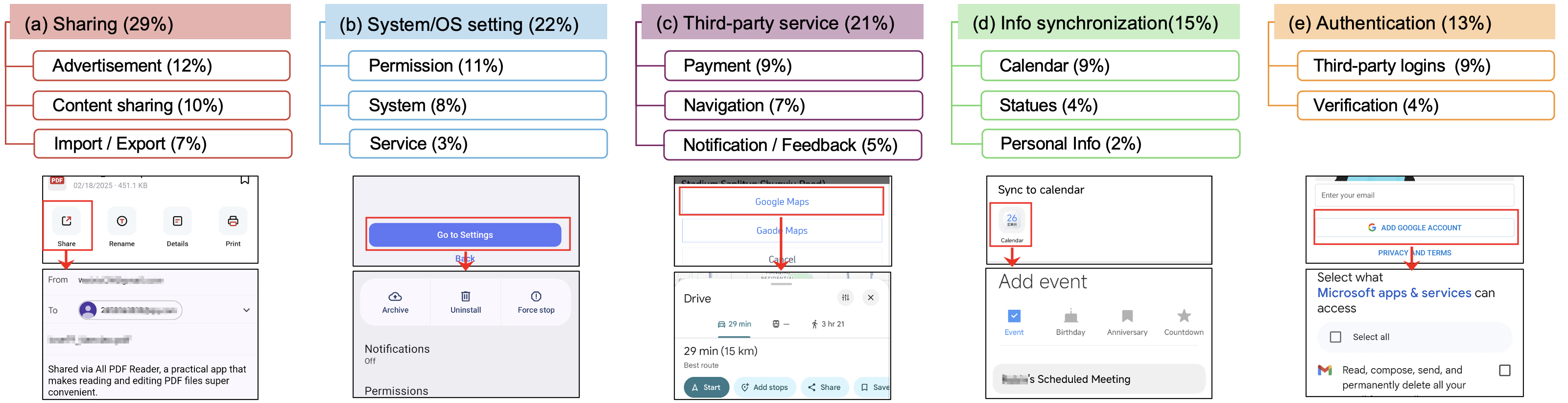}
\vspace{-0.05in}
\caption{Example of 5 categories of inter-app functionality.}
\Description{Example of 5 categories of inter-app functionality.}
\label{fig:pilot-study}
\vspace{-0.1in}
\end{figure*}

\section{Motivational Study}
\label{sec_motivation}
To better understand the inter-app functionalities in real-world practice, we carry out a pilot study to examine their prevalence.
Inter-app functionality means that it involves two or more different apps coordinating and interacting to achieve specific user goals. 
We also categorize the inter-app functionalities, to facilitate understanding of their business logic and the design of our approach for generating the testing path of these functionalities. 

\subsection{Data Collection}
\label{sec_motivation_data_collection}
Experimental dataset is collected from one of the largest Android UI datasets Android in the Wild~\cite{rawles2024androidinthewild}, which has a great number of human demonstrations of device interactions (the screens and actions).
We randomly select 500 apps and decompile them to determine if there is inter-app functionality in apps by analyzing the `<queries>' and `<intent>' tags in \textit{AndroidManifest.xml} file. 437 (87.4\%) apps are extracted using the above method. Then, the two authors manually check the selected apps to ensure they have inter-app functionality. The third author rechecks the results until a consensus is reached. A total of 763 inter-app functionalities are collected.

\subsection{Categorizing Inter-app Functionalities}
During the manual label process, we noticed the existence of different types of inter-app functionalities, and categorizing these functionalities will aid in the design and evaluation of related methods. According to the card sorting method~\cite{spencer2009card}, we classify these inter-app functionalities into 5 categories, including \textit{sharing, system/OS setting, third-party service, info synchronization, and authentication}. The detailed information is as follows:

\textbf{Sharing (29\%)}:
As shown in Figure~\ref{fig:pilot-study} (a), this category refers to the sharing of content between apps, such as advertisement link, import, export, etc. This includes scenarios where users transfer files, images, posts, or links across platforms, often appearing in social media, file-sharing, or messaging apps, etc.

\textbf{System/OS setting (22\%)}:
As shown in Figure~\ref{fig:pilot-study} (b), this category refers to managing system-level permissions or settings through inter-app actions, such as location, camera access, etc. 

\textbf{Third-party service (21\%)}:
As shown in Figure~\ref{fig:pilot-study} (c), this category includes interacting with external content like reviews, navigating between apps for feedback purposes, and payment, etc. These functionalities often involve redirection from one app to external platforms and then returning after the action is completed.

\textbf{Info synchronization (15\%)}:
As shown in Figure~\ref{fig:pilot-study} (d), this category involves the synchronization of user data across different applications or services, such as calendar events, user statuses, personal information, etc.

\textbf{Authentication (13\%)}:
As shown in Figure~\ref{fig:pilot-study} (e), this category encompasses authentication processes that require users to verify their identity through external platforms or services. Users need to authenticate through a social media account, email, or another third-party service, and return to the original app after the verification.

\section{Approach}
\label{sec_approach}
To address the challenges of openness and unpredictability in inter-app functionality testing, we propose {\tool}, an automated GUI testing approach that implants realistic conversational memories into the LLM's reasoning process. Inspired by the implantation and reconstruction of human memory~\cite{loftus1988memory,garry1996imagination,loftus1997creating,loftus1989misinformation,loftus1979malleability}, {\tool} transforms extracted knowledge into memories that closely resemble the LLM's natural interaction memory. Unlike the traditional Retrieval-Augmented Generation (RAG) method that provides external knowledge as supplementary context during the reasoning process, these implanted memories~\cite{han2024chain,kansal2024chains,pan2024conv} are integrated into the LLM's own experience, allowing the model to truly perceive previous experiences and significantly enhance its ability to handle inter-app functionality.
\begin{figure*}[htb]
\centering
\vspace{0.1in}
\includegraphics[width=17.6cm]{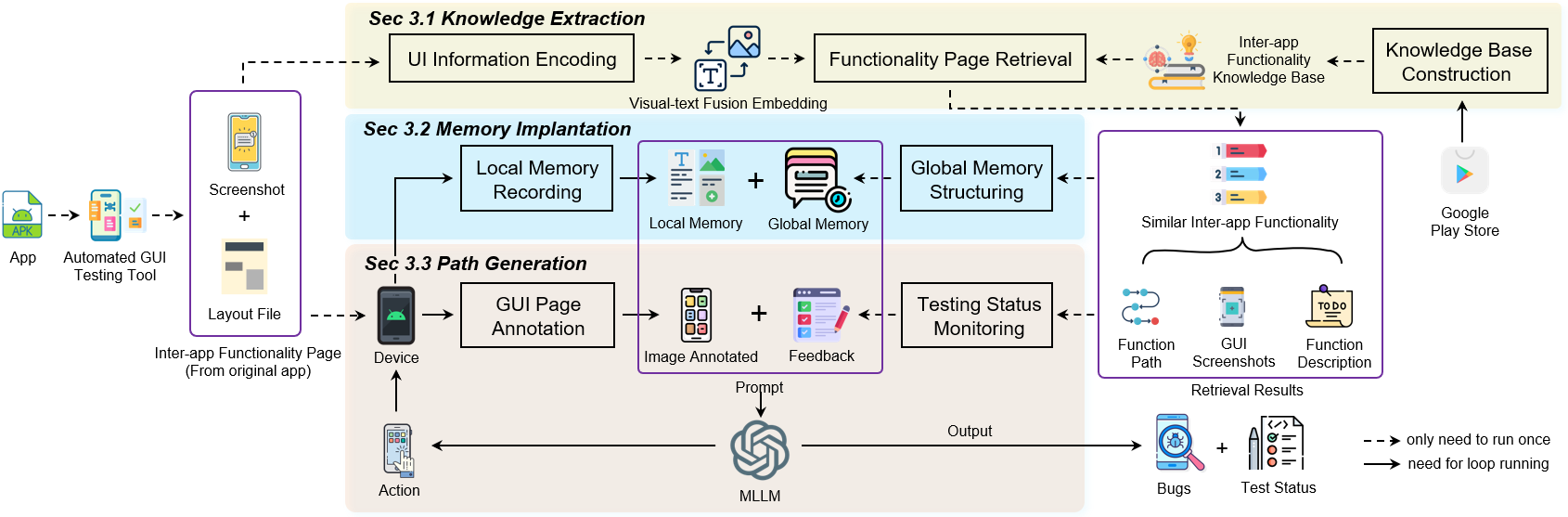}
\vspace{-0.1in}
\caption{Overview of {\tool}.}
\Description{Overview of {\tool}.}
\label{fig:overview}
\vspace{-0.1in}
\end{figure*}

As shown in Figure \ref{fig:overview}, {\tool} consists of three phases:
\textbf{Knowledge Extraction.} This phase captures inter-app interactions from real-world apps, encoding them into a unified multimodal (visual-textual) format and storing them in a \textit{Inter-app Functionality Knowledge Base}. When testing begins, obtain knowledge of inter-app testing by searching for pages with similar inter-app functionality.
\textbf{Memory Implantation.} Extracted knowledge is reconstructed into realistic conversational scenarios structured similarly to the LLM's inherent memory. These synthetic memories are categorized into \textit{Local Memory} (real-time contextual interactions) and \textit{Global Memory} (aggregated similar functionality interactions), 
effectively embedding authentic experiences into the model.
\textbf{Path Generation.} Leveraging the implanted memories, an MLLM-based agent iteratively generates GUI interaction paths using Chain-of-Thought prompting. A \textit{Testing Status Monitor} tracks execution and provides real-time feedback, allowing dynamic adjustments and ensuring accurate testing paths.

{\tool} can be integrated with existing GUI testing tools as a plugin, automatically activated when functional pages between apps are detected during the tool testing process(e.g., triggered by an app change). It takes only the current page with inter-app functionality (original app page) as input, 
without requiring human-written task descriptions. Therefore, {\tool} reduces manual effort and avoids inaccuracies introduced by task-specific prompts. This design ensures broad applicability across diverse testing scenarios, enhancing path generation accuracy and robustness.

\subsection{Knowledge Extraction}
\label{subsec_approach_App-level RAG}
The theory of human memory emphasizes that memory is reconstructable and implanted by previous knowledge and experience~\cite{loftus1988memory,garry1996imagination,loftus1997creating,loftus1989misinformation,loftus1979malleability}. Similarly, before embedding experiential memory into LLM, a structured knowledge base must be established first. Given that inter-app functionalities within the same category typically share similar GUI structures and interaction patterns (as described in Section \ref {sec_motivation}), we extract these interactions from real-world apps and build a comprehensive knowledge base. To effectively represent inter-app functionality, we designed a multimodal encoding method that integrates visual (annotated GUI screenshots) and textual (UI element, app metadata) information to encode the first page containing inter-app functionality (in original app). Meanwhile, we also encode the first page of the inter-app functionality in the knowledge base using the same encoding method. Finally, we design an embedding-based retrieval method to retrieve the most similar functionality by comparing the embedding information of the GUI on the first page of cross-app functionality.

\subsubsection{\textbf{Functionality Knowledge Base Construction}}
\label{subsec_cross_app_knowledge_base}
To support retrieval-augmented testing path generation, we construct an Inter-app Functionality Knowledge Base. 
Specifically, we extract multimodal information from inter-app functionality test cases. Then, we organize the extracted information into a structured representation to facilitate efficient retrieval.
(1) \textit{Functionality description.} High-level description of the inter-app functionality.
(2) \textit{Expected outcome.} The expected result of the functionality.
(3) \textit{Actionable UI widgets.} Extracted from View Hierarchy Files, including clickable widgets, text inputs, and interactive elements.
(4) \textit{Widget attributes.} Text content, type, position, and hierarchy structure.
(5) \textit{Annotated GUI screenshots}: Screenshots with actionable widgets highlighted, enabling visual retrieval of similar UI structures.
(6) \textit{Testing path}. A step-by-step execution log capturing user interactions.

Specifically, we extract text labels and widget types from the view hierarchy file through automated scripts. GUI widgets are automatically visually annotated based on predefined operation categories, as shown in Section \ref{subsubsection_GUI Page Annotation}. The extracted UI screenshots are automatically constructed as long images to preserve the context of test execution.
For functionality description, we manually summarize and annotate the description of the inter-app functionality from the app documentation.

\textbf{Database Construction.} After extracting multimodal information from historical test cases, we organize the data into a structured knowledge base that enables efficient retrieval and adaptation. Due to space limitations, we upload the structure and detailed information of our knowledge base to our website. To enable fast retrieval of relevant test cases, we index the first GUI page of each functionality in the knowledge base using multimodal embeddings as shown in Section \ref{subsec_approach_UI Information Encoding}. 





\subsubsection{\textbf{UI Information Encoding}}
\label{subsec_approach_UI Information Encoding}
Accurate retrieval of similar inter-app functionalities relies on high-quality representation of the GUI page. Since GUI information consists of both visual and textual information, we design a multimodal encoding mechanism that effectively captures both modalities.
To achieve this, we employ a vision-language encoding model, GME~\cite{zhang2024gme}, generating unified embeddings for GUI screenshots and textual descriptions. Specifically, given a GUI page with inter-app functionality, we extract screenshots and their corresponding view hierarchy files.

\begin{figure}[htb]
\centering
\includegraphics[width=8.3cm]{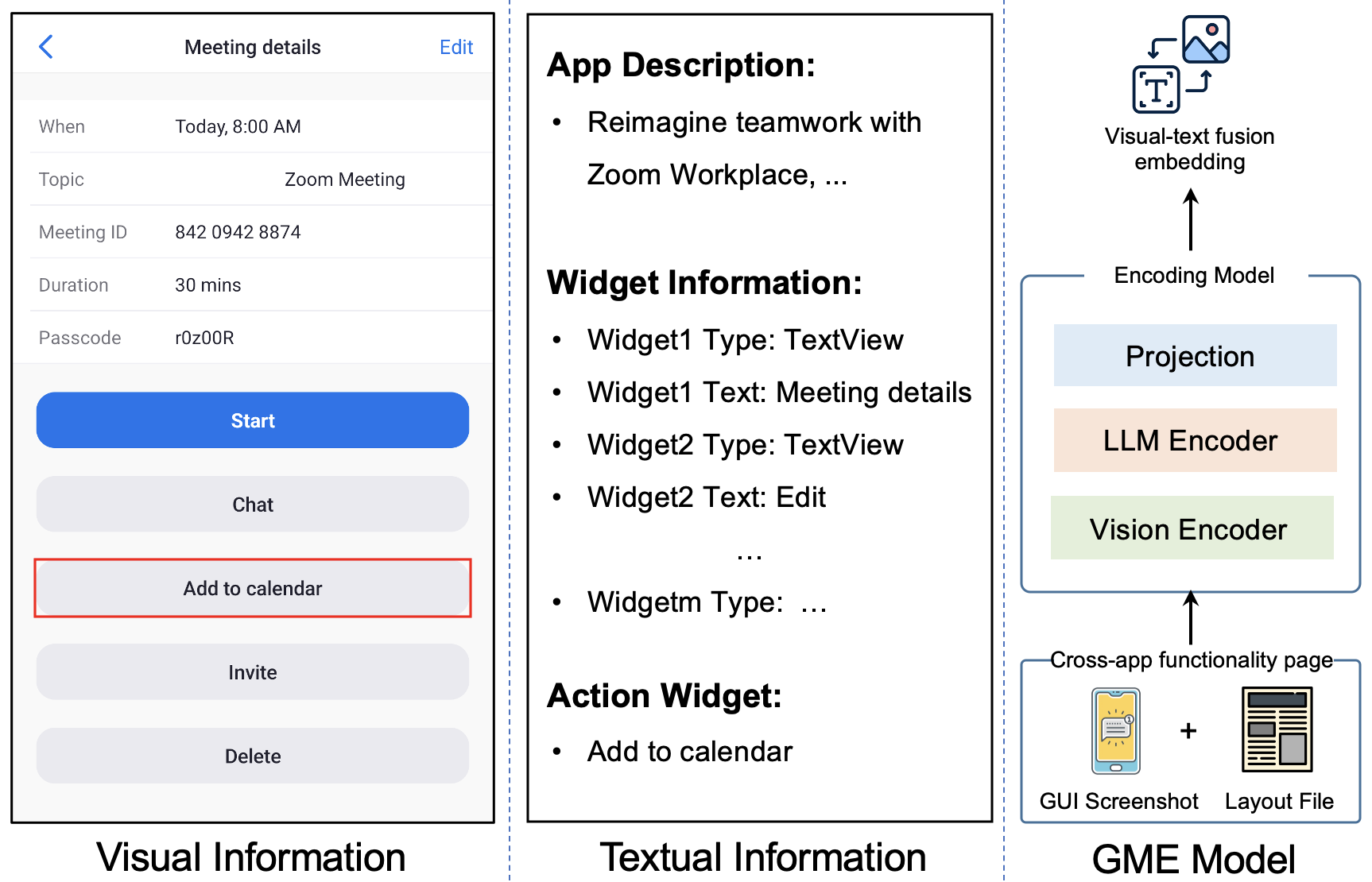}
\vspace{-0.1in}
\caption{Example of the UI information encoding.}
\Description{Example of the UI information encoding.}
\label{fig:encoding}
\vspace{-0.1in}
\end{figure}

\textbf{UI information extraction and annotation.} As shown in Figure \ref{fig:encoding}, we extract the textual information of the GUI pages and annotate the visual information of the GUI pages.
\textit{Textual information.} We extract textual information (widget information, action widget) from the view hierarchy file and combine it with app metadata (app descriptions from app stores). This ensures that semantic aspects of the interface are incorporated into the embedding.
\textit{Visual information.} We annotate the GUI screenshot with layout structure (widget positions , inter-app action) from the view hierarchy file.

\textbf{Multimodal Encoding model.} Getting the extracted and annotated GUI information, we utilize the GME model to generate unified embeddings that seamlessly integrate both visual and textual features. It consists of three main components: Vision Encoder, LLM Encoder, and Projection Layer, forming an encoding model that outputs a visual-text fusion embedding. The Vision Encoder processes the GUI screenshot to extract spatial and structural information, which captures UI element positions, colors, layouts, and component interactions.
This layer enables the model to understand how GUI components are arranged and how they visually relate to each other.
The LLM Encoder processes textual information present in the layout file and any textual content extracted from the GUI screenshot, which helps in aligning UI elements with their intended purpose, making it crucial for functionality-aware testing. The Projection Layer maps the vision and language representations into a shared embedding space, which bridges the gap between visual and textual modalities, ensuring that the representations from the Vision Encoder and LLM Encoder can be effectively combined.
By processing these inputs, the model generates an embedding that encapsulates both semantic and visual aspects of GUI.





\subsubsection{\textbf{Functionality Page Retrieval}}
\label{subsubsec_retrieval_reranking}
After encoding the first page of a cross-app functionality into a unified multimodal embedding, we design a two-stage retrieval strategy to efficiently and accurately retrieve similar functionalities from the Functionality Knowledge Base. The input to our retrieval module is the embedding of the first page of a cross-app functionality, and the retrieval database consists of first-page embeddings of previously seen functionalities. The output is a similarity score that quantifies the functional relevance between the query and retrieved functionalities. The retrieval process consists of embedding-based retrieval and re-ranking, ensuring that the most contextually relevant functionalities are prioritized for automated testing path generation.

\textbf{Stage 1: Retrieval.} Given the first GUI page embedding $e_q$ generated by GME, we retrieve the \textit{top-k} most similar embeddings from the Functionality Knowledge Base using cosine similarity: ${Sim}(e_q, e_i)$
where $e_q$ is the query embedding, and $e_i$ is an embedding from the knowledge base.
\textbf{Stage 2: Re-ranking.}
To refine the ranking, we introduce a cross-modal re-ranking model, which jointly evaluates the query GUI page and each retrieved candidate in a higher-dimensional contextual space. Each retrieved functionality is paired with the query functionality page by concatenating its GUI screenshot and layout file (textual structure). These pairs are re-encoded using GME, preserving both textual semantics and visual information. A fully connected (FC) layer is fine-tuned to produce a final relevance score that better reflects functional similarity beyond raw embeddings. 
By combining retrieval with re-ranking, our retrieval module effectively identifies the most functionally relevant GUI pages, enhancing the completeness and accuracy of inter-app testing.




\subsection{Memory Implantation}
\label{subsec_approach_history_augmented}
Effectively implanting memory into LLM requires aligning the structured semantic knowledge precisely with how the model naturally forms and recalls its own memory. Inspired by cognitive psychology theories emphasizing that meaningful memories must align closely with an individual's intrinsic cognitive structures, we design the memory implantation process to mimic the LLM's inherent conversational memory structure. Unlike conventional RAG, which simply provides external knowledge as supplementary context, our structured memory implantation transforms retrieved multimodal knowledge into realistic, conversational interactions that appear as genuine past experiences from the LLM's perspective.

To achieve this, we propose a memory structure comprising \textit{global memory} and \textit{local memory}. The \textit{global memory} structures previously encountered inter-app interaction scenarios into a conversational form resembling the model's natural memory formation, allowing the LLM to believe it has prior experience with similar tasks. Complementing this, the \textit{local memory} captures real-time GUI interactions and context shifts during ongoing tests, ensuring the LLM maintains accurate inter-app functionality interaction.
The necessity of structured memory implantation~\cite{loftus1988memory,loftus1997creating,han2024chain} arises precisely from the model's cognitive alignment that structured memories allow the LLM to internalize interactions naturally, significantly enhancing inference coherence and decision accuracy. Through prompt, these memories become part of the model's immediate reasoning context, enabling dynamic recall of relevant past interactions, thereby adaptive decision-making.

\begin{figure}[htb]
\centering
\includegraphics[width=8.5cm]{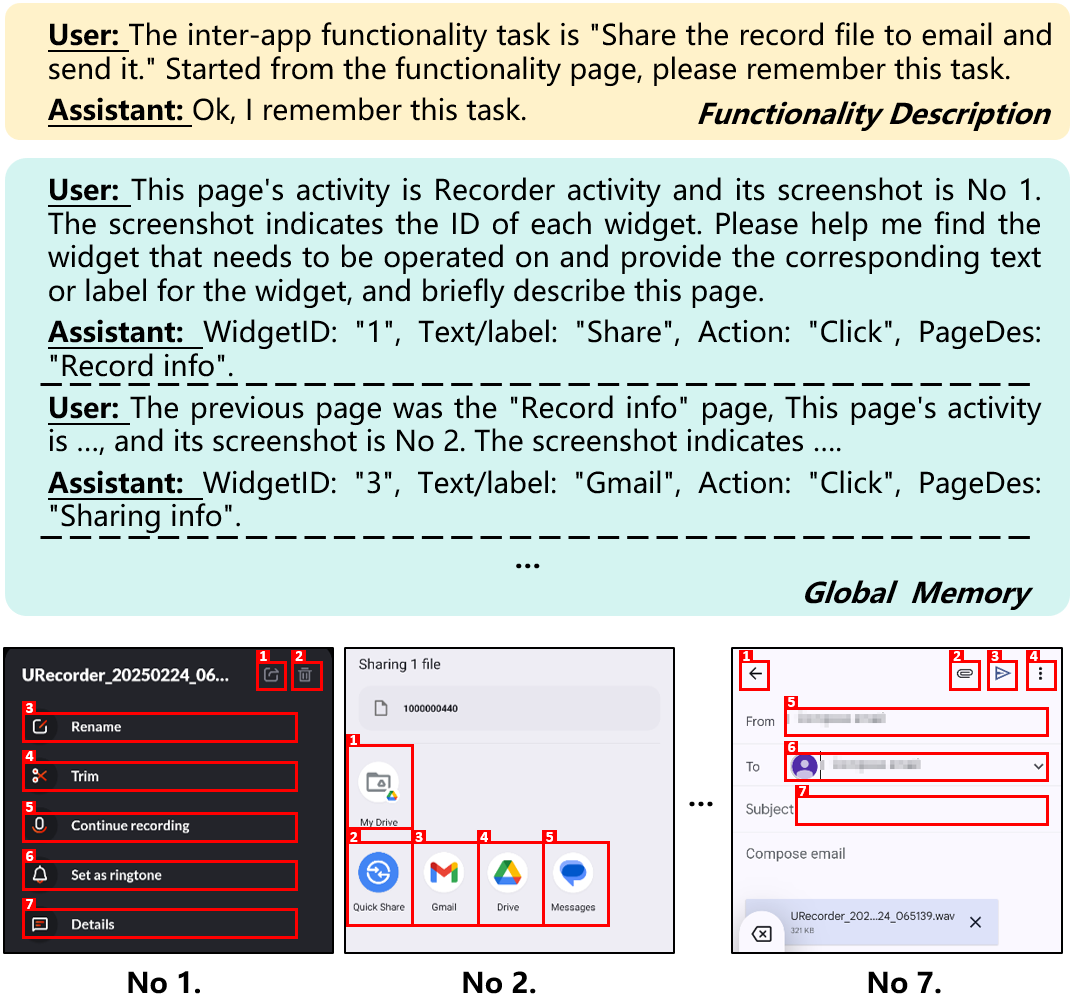}
\vspace{-0.15in}
\caption{Example of the global memory structuring.}
\Description{Example of the global memory structuring.}
\label{fig:globel-memory}
\vspace{-0.1in}
\end{figure}

\subsubsection{\textbf{Global Memory Structuring}}
To enhance LLM-based test path generation, we incorporate global memory by retrieving and structuring relevant inter-app functionalities into an interactive, conversational format, closely resembling the model's intrinsic memory formation process. Cognitive psychology emphasizes that memories aligning with natural cognitive patterns are more effectively internalized. Therefore, our global memory is intentionally structured as conversational scenarios rather than static descriptions. As shown in Figure \ref{fig:globel-memory}, each global memory interaction explicitly includes 3 elements: (1) \textit{Functionality description}, clearly outlining the inter-app functionality's semantic context. (2)  \textit{Annotated GUI screenshots} that visually clarify UI elements with precise widget identifiers. (3) Structured interaction steps formatted as sequential dialogues between a user (query) and an assistant (response).

Specifically, the retrieved knowledge is automatically reformatted into a conversational memory through our proposed memory structuring algorithm. Initially, the functionality description is introduced as a user query to define the semantic intent explicitly. Subsequently, GUI screenshots and corresponding textual descriptions are sequentially provided, prompting the LLM to identify and select appropriate UI widgets based on historical interaction context. This structured query-response format allows LLMs to dynamically recall semantic associations between visual UI elements, textual instructions, and intended actions, substantially reducing semantic ambiguity. 
Each structured interaction step reinforces the functional objective, enhancing decision accuracy and significantly reducing irrelevant actions during test generation.

\begin{figure}[htb]
\centering
\includegraphics[width=8.3cm]{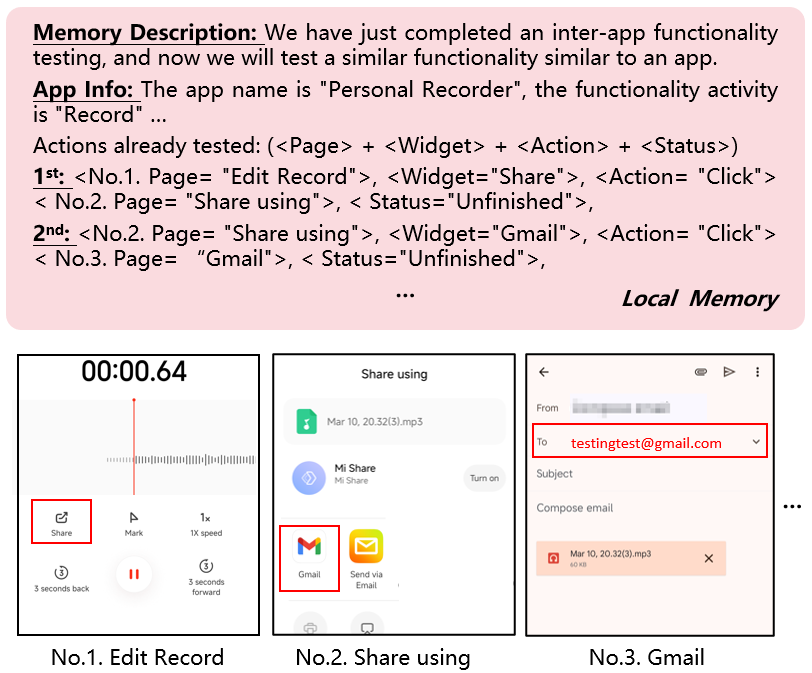}
\vspace{-0.1in}
\caption{Example of the local memory recording.}
\Description{Example of the local memory recording.}
\label{fig:local-memoryy}
\vspace{-0.1in}
\end{figure}

\subsubsection{\textbf{Local Memory Recording}}
\label{subsubsec_local_history}
To further enhance adaptive decision-making and real-time contextual accuracy during inter-app functionality testing, we implement a \textit{local memory} recording mechanism as shown in Figure \ref{fig:local-memoryy}. Local memory dynamically captures detailed interactions within the current test session, providing the LLM with immediate, structured feedback on executed actions and GUI state transitions.

Specifically, local memory recording systematically structures real-time interaction data into comprehensive memory descriptions, clearly outlining: (1) \textbf{App Information}, including the current app name and the functionality being tested; (2) \textbf{Executed Actions}, precisely logging each action performed along with corresponding UI widget interactions (e.g., button clicks such as ``Share'' or ``Gmail''); and (3) \textbf{Interaction Status}, explicitly stating whether each action has been completed or remains unfinished, clearly mapping the ongoing state of the test scenario.

As shown in Figure \ref{fig:local-memoryy}, local memory provides a step-by-step record of the ongoing test session, clearly documenting the transition from the initial ``Edit Recor'' page, through the ``Share using'' intermediate state, and ultimately to the ``Gmail'' interaction stage. By continuously updating and structuring this detailed local memory log, our method ensures the LLM maintains accurate situational awareness. This structured real-time memory trace allows the model to quickly identify previously executed actions and their outcomes, thus effectively avoiding redundant or erroneous operations and enabling immediate corrective actions when unexpected states are encountered.

\subsection{Path Generation}
\label{subsec_Path Generation}
With structured memories implanted into the LLM, the final step involves effectively leveraging these memories to generate adaptive, accurate testing paths. 
Specifically, {\tool} receives only the current inter-app functionality page as input. Using the implanted global memory, the LLM dynamically references structured past interactions, effectively inferring the intended next steps even when GUI elements don't provide explicit semantic cues. Concurrently, the continuously updated local memory provides real-time context, clearly documenting executed actions, which further helps the model avoid redundant or conflicting operations. \textit{Testing Status Monitor} continuously compares the current test progress (visual and textual information) against entries stored in the global memory. It detects deviations by analyzing not only the alignment between the current state and stored structured memories but also leveraging the LLM's inherent reasoning capability to evaluate the relevance of GUI elements based on contextual coherence rather than relying solely on exact knowledge base matches. If inconsistencies or deviations occur, the monitor provides immediate corrective feedback, enabling the LLM to adaptively adjust its strategy, enhancing the robustness and completeness of test generation.

\begin{figure}[htb]
\centering
\vspace{-0.05in}
\includegraphics[width=8.5cm]{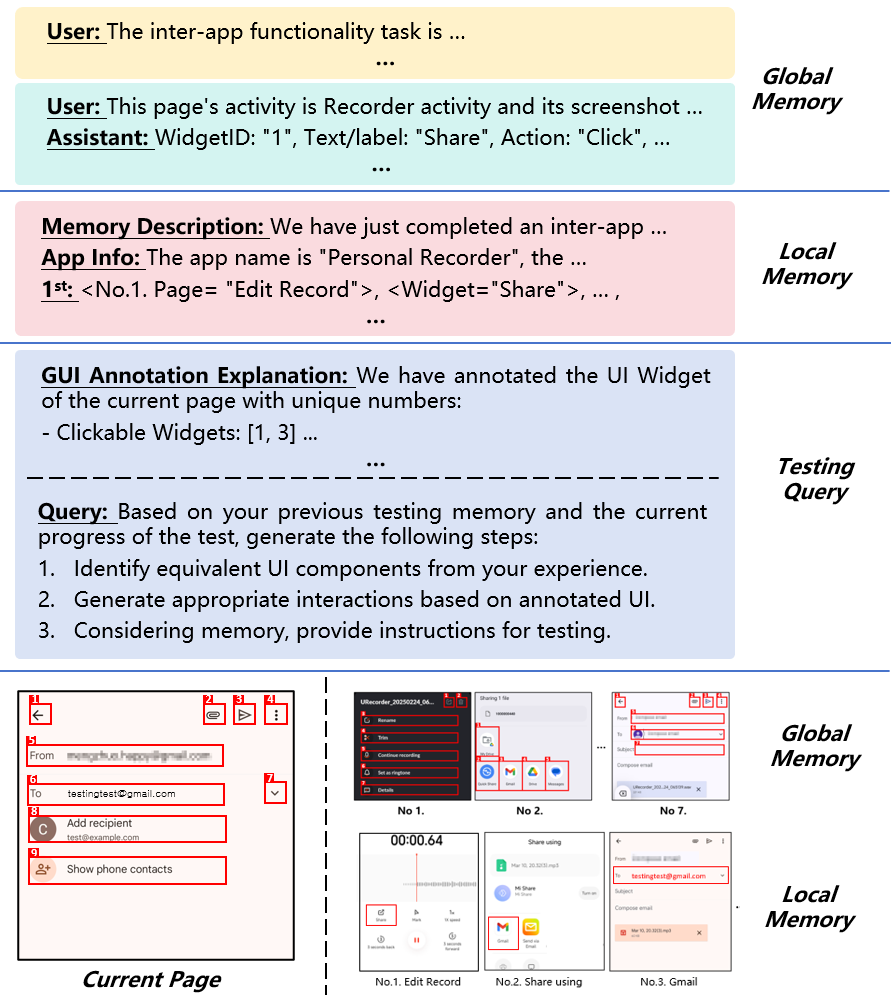}
\caption{Example of the prompt of {\tool}.}
\Description{Example of the prompt of {\tool}.}
\label{fig:prompt}
\vspace{-0.1in}
\end{figure}

\subsubsection{\textbf{GUI Page Annotation}}
\label{subsubsection_GUI Page Annotation}
The initial stage of testing involves identifying and labeling interactive elements within the GUI. We automate the detection and annotation of action widgets.
We first extract the view hierarchy file of the current GUI page, which provides a hierarchical structure of all UI widgets along with their attributes. This file contains key metadata such as widget types, positions, identifiers, and interactive properties. We determine which widgets are actionable and highlight them visually by overlaying red bounding boxes. Each interactive element is assigned a unique numerical label (e.g., 1, 2, 3, 4), making it easier for the MLLM to recognize and interact with specific widgets during testing.
Next, by inputting the annotated screenshots, MLLM will understand these annotations and generate interactions with the annotation widgets. 
This annotation phase is essential as it establishes a clear mapping between the GUI layout and the testing workflow. 
By structuring the UI elements in a way that the model can systematically reference, we improve the precision of test execution, focusing on the most critical widgets that influence the app's behavior.


\subsubsection{\textbf{Testing Status Monitoring}}
\label{subsubsec_testing_monitor}
To effectively manage the openness and complexity inherent in inter-app functionality testing, we introduce a dedicated \textit{Testing Status Monitor}. Instead of merely relying on straightforward matching against stored historical paths, which might limit the adaptability in open scenarios.

The monitor is selectively activated to balance overhead and effectiveness, triggered primarily under critical conditions: (1) when the execution returns to the original app following inter-app interaction, ensuring successful completion; and (2) when a predefined interaction threshold indicates potential divergence or uncertainty during the testing process. Upon activation, the monitor assesses three possible conditions: (1) successful completion of the intended functionality, (2) correct but incomplete execution requiring additional interactions, or (3) identification of significant errors necessitating immediate corrective actions.
The monitor combines the historical reference path and the GUI screenshot of the test execution into a long image, achieving visual alignment. Instead of relying on exact pixel-wise matching, the LLM conducts semantic alignment through visual reasoning, identifying interactions' semantic consistency rather than just visual similarity. 
The monitor interprets visual information through context and identifies the semantic roles of UI widgets.
The monitor utilizes LLM's semantic reasoning to infer implicit functional results, rather than simply matching explicit states. For instance, even if visual elements slightly differ, the LLM can infer whether the functional objective, such as successfully initiating an email sharing functionality, has been semantically fulfilled based on the textual context and action sequence logic.
If discrepancies or deviations are detected, the monitor proactively generates structured, semantically rich feedback, guiding the LLM to dynamically adjust subsequent interactions.

\subsection{Implementation}
In our implementation, we utilize the GPT-4 Vision model
(gpt-4-o)~\cite{gpt4o} as MLLM to handle both textual and visual information during the testing process. It obtains the view hierarchy file of the current GUI page through UIAutomator~\cite{uiautomator} to extract text information of the input widgets.
If multiple screenshots are needed, we combine them into a single large image. This approach allows us to input comprehensive visual information cohesively, ensuring the model processes all necessary contexts together.
Additionally, when the limit is exceeded, we delete the earlier test records until it satisfies the constraints.
{\tool} is implemented as a fully automated GUI testing tool, which uses or extends the following tools: VirtualBox and the Python pyvbox~\cite{pyvbox} for running and Android Debug Bridge (ADB)~\cite{Adb} for interacting with the app.

\section{Experiment Design}
\label{sec_Experiment_Design}

\begin{itemize}[leftmargin=*]
\item \textbf{RQ1: (Testing path accuracy and coverage)} How effective is {\tool} in achieving testing coverage?
\end{itemize}

For RQ1, we first present the testing path accuracy of {\tool}, and we also compare {\tool} with commonly used and state-of-the-art baseline approaches. 

\begin{itemize}[leftmargin=*]
\item \textbf{RQ2: (Ablation Study)} 
What is the contribution of the (sub-) modules of {\tool} for testing path accuracy and coverage?
\end{itemize}

For RQ2, We conduct ablation experiments to evaluate the impact of each (sub-) module on the performance.

\begin{itemize}[leftmargin=*]
\item \textbf{RQ3: (Usefulness Evaluation)} Could our proposed {\tool} detect more bugs in real-world situations?
\end{itemize}

For RQ3, we use {\tool} to automatically explore the app from Google Play, detect unseen bugs, and issue the detected bugs to the development team.

\subsection{Dataset}
\label{subsec_experiment_dataset}
The dataset comes from 763 inter-app functionalities of 437 apps collected from our pilot study in Section \ref{sec_motivation}. Please note that we use different apps for the knowledge base and testing set.

\textbf{For the inter-app functionality knowledge base}, we first follow the following app selection and knowledge base construction rules: randomly select 30 different inter-app functionalities for each inter-app functionality category, totaling 150 functionalities from 89 apps. Then we construct the knowledge base according to the knowledge base construction approach in Section \ref{subsec_cross_app_knowledge_base}.
Please note that we follow the name of the app to ensure there is no overlap between the testing dataset and the knowledge base.

\textbf{For the testing data of RQ1 and RQ2}, considering the lack of benchmarks for inter-app functionality in current research, we manually collected and annotated the testing data, and designed a benchmark that can be used for the evaluation of subsequent automated testing tools. To meet the distribution of functions in the real world, we constructed the dataset based on the proportions obtained from the pilot study in Section \ref{sec_motivation}. We manually check each app and filter them according to the following rules: (1) All baselines can run the app. (2) UIAutomator~\cite{uiautomator} can obtain the view hierarchy file and its GUI screenshot. (3) all apps involved in the inter-app functionality of the app are not used in the knowledge base. Finally, we select 100 inter-app functionalities from 63 apps as the test set, and the ratio of each functionality category meets the distribution in the pilot study.

We recruit 3 software testers from different companies online, all of whom major in computer science and have more than 4 years of software testing experience.
Following the open coding protocol~\cite{seaman1999qualitative}, two testers manually run each inter-app functionality, write test scripts for that functionality, and record test screenshots and view hierarchy files to ensure that each functionality test is completed and returned to the tested app. We strictly follow the script writing rules of Android in the Wild and other benchmarks. For the sake of fairness, we refer to the GUI testing scenario of {\tool} and don't write a task description for it.
Then, each tester iteratively merges similar codes, and any disagreement regarding the categorization will be handed over to the third experienced tester for double-checking. 




\textbf{For RQ3,} we further evaluate the usefulness of {\tool} in detecting unseen bugs. We randomly select a total of 180 apps with a download volume of over 100K from 12 different software categories. We ensure that each selected app has inter-app functionality based on the Android manifest file. We use the same configurations as the previous experiments. Once a bug is spotted, we create an issue report by describing the bug, and report them to the app development team through the issue reporting system or email.

\subsection{Baselines}
\label{subsec_experiment_baseline}
To demonstrate the advantage of {\tool}, we compare it with 15 commonly used and state-of-the-art automated GUI testing techniques. 
We roughly divide them into random-based, model-based, learning-based methods, and combinational methods to facilitate understanding.

For random-/rule-based methods, we use Monkey~\cite{Monkey}, Droidbot~\cite{li2017droidbot} and Time-Machine~\cite{dong2020time}. For model-based methods, we use WCTester\cite{zheng2017automated,zeng2016automated}, Fastbot~\cite{cai2020fastbot} and ComboDroid~\cite{wang2020combodroid}. For learning-based methods, we use Humanoid~\cite{li2019humanoid} and Q-testing~\cite{pan2020reinforcement}. 
For the combinational methods, 
we use the experimental setup as their original paper to derive the following 3 baselines, i.e, QTypist~\cite{liu2023fill} is integrated with APE~\cite{gu2019practical} (APE+QT), Toller~\cite{wang2021infrastructure} is integrated with Stoat~\cite{su2017guided} (Stoat+TO), Vet~\cite{wang2021vet} is integrated with APE~\cite{gu2019practical} and (APE+VE). 
For LLM-based methods, we use GPTDroid~\cite{liu2024make}, AUITestAgent~\cite{hu2024auitestagent}, DroidAgent~\cite{yoon2023autonomous}, and VisionDroid~\cite{liu2024vision}.

\subsection{Experimental Setup}
\label{subsec_experiment_Setup}
We deploy the baselines and {\tool} on a 64-bit Ubuntu 18.04 machine and evaluate them on Google Android 7.1 emulators. 
Considering that our testing scenario is aimed at inter-app functionality, we write a script to automatically run the tested app so that its current page contains inter-app functionality.
Following common practice~\cite{gu2019practical,li2017droidbot}, we pre-set accounts that need to be login and set corresponding preset scripts for different baselines to avoid possible interference.
To ensure fair and reasonable use of resources, we set up the running time of each baseline tool in one inter-app functionality to 20 minutes, which is widely used in other GUI testing studies~\cite{su2021benchmarking,fan2018large,li2017droidbot,gu2019practical}.
We manually optimized the automated testing tools based on the configuration suggestions provided by them.
We run each tool three times and obtain the average performance to mitigate potential bias.

We measure the performance from testing coverage and path accuracy of our {\tool} and baselines.
For testing coverage, we obtain the average page coverage and average action coverage~\cite{wang2020combodroid,li2019humanoid,rawles2024androidinthewild,song2024visiontasker,sager2025ai,su2021benchmarking,zhang2024large}.
For accuracy, we adopt Exact Match Accuracy (EM)~\cite{song2024visiontasker,sager2025ai,zhang2024large}, which calculates the percentage of instances in the test set where the predicted sequence exactly matches its corresponding ground-truth sequence. 
We also calculate the time required to fully test an app using the baseline and the monetary cost of the LLM-based method.

\section{Results and Analysis}
\label{sec_results}
\subsection{\textbf{Performance of Coverage (RQ1)}}
\label{sec_results_RQ1}
We present the evaluation results of {\tool} and the baseline approaches in Table \ref{tab:RQ1}. The results demonstrate that {\tool} substantially outperforms existing automated GUI testing approaches across all measured metrics.

\begin{table}[htb]
\vspace{-0.05in}
\renewcommand\arraystretch{0.98} 
\caption{Performance of {\tool} and baselines. (RQ1)}
\vspace{-0.1in}
\label{tab:RQ1}
\centering
\footnotesize
\begin{tabular}{p{1.7cm}<{\centering} | p{0.7cm}<{\centering} | p{0.8cm}<{\centering} || p{1.0cm}<{\centering} || p{0.7cm}<{\centering} | p{0.7cm}<{\centering}}
\toprule
\multirow{2}*{\textbf{Baselines}} & \multicolumn{2}{c||}{\textbf{Average coverage}} & \textbf{Accuracy} & \multicolumn{2}{c}{\textbf{Average Cost}}  \cr 
 & \textbf{Page} & \textbf{Action} & \textbf{EM} & \textbf{Time} & \textbf{Money}\\
\midrule
\multicolumn{6}{c}{Random-based method}\\
\midrule
Monkey & 0.08 & 0.09  & 0.00 & 19.7 & -\\ 
Droidbot & 0.09 & 0.09  & 0.01 & 19.5 & - \\ 
Time-Machine & 0.09 & 0.10 & 0.03 & 19.5 & -\\  
\midrule
\multicolumn{6}{c}{Model-based method}\\
\midrule
WCTester & 0.12 & 0.13  & 0.03 & 19.3 & -\\ 
Fastbot & 0.14 & 0.14  & 0.04 & 18.9 & -\\ 
ComboDroid & 0.16 & 0.18  & 0.05 & 18.6 & -\\ 
\midrule
\multicolumn{6}{c}{Combinational method}\\
\midrule
APE+QT & 0.18 & 0.22 & 0.05 & 19.3 & -\\ 
Stoat+TO & 0.15 & 0.17 & 0.03 & 19.4 & -\\ 
Ape+VE & 0.14 & 0.15  & 0.07 & 19.1 & -\\ 
\midrule
\multicolumn{6}{c}{Learning-based method}\\
\midrule
Humanoid & 0.10 & 0.10  & 0.03 & 19.2 & -\\ 
Q-testing & 0.11 & 0.12  & 0.02 & 19.4 & -\\ 
\midrule
\multicolumn{6}{c}{LLM-based method}\\
\midrule
GPTDroid & 0.31 & 0.33  & 0.13 & 17.3 & 0.88 \\ 
DroidAgent & 0.28 & 0.30  & 0.11 & 18.9 & 1.19 \\ 
AUITestAgent & 0.27 & 0.28  & 0.10 & 18.6 & 1.11 \\ 
VisionDroid & 0.36 & 0.38  & 0.19 & 17.9 & 1.14 \\ 
\midrule
\textbf{{\tool}} & \textbf{0.84} & \textbf{0.85}  & \textbf{0.70} & \textbf{7.1}  & \textbf{0.56} \\ 
\bottomrule
\end{tabular}
\vspace{0.05in}
\scriptsize
\textbf{\textit{Notes:}} The unit of ``Time'' is min, and the unit of ``Money'' is``\$''.
\vspace{-0.1in}
\end{table}

Specifically, {\tool} achieves an average page coverage of 0.84 and action coverage of 0.85. Compared to the best baseline, VisionDroid, {\tool} with approximately 133\% higher page coverage (0.84 vs. 0.36) and 124\% higher action coverage (0.85 vs. 0.38). This increase indicates that {\tool} effectively explores and interacts with more diverse inter-app functionalities.
In Exact Match (EM) accuracy, {\tool} achieves 0.70, which achieve 268\% higher than the best baseline, VisionDroid.
Regarding average execution cost, {\tool} completes each inter-app functionality test in an average of 7.1 minutes, faster than GPTDroid (17.3 minutes), representing approximately a 144\% improvement. Additionally, {\tool} achieves the lowest monetary cost (\$0.56), making it both efficient and cost-effective.

We further analyze the reasons for the excellent performance of {\tool}.
First, {\tool} manages complex inter-app interactions by leveraging historical inter-app testing paths, which significantly reduces semantic ambiguity. 
Second, the memory implanting of {\tool} effectively maintains task-aware contextual reasoning of multiple apps, enabling it to precisely recognize the current testing context even after switching apps. Such as repeatedly executing irrelevant actions within secondary apps, thus significantly enhancing testing accuracy and avoiding unintended loops.
Third, {\tool} accurately identifies necessary permission prompts or authorization actions across apps, thereby avoiding incorrect or unauthorized interactions that frequently occur with methods lacking semantic guidance. This advantage significantly improves test path accuracy in sensitive scenarios such as permission management. 
Due to the space limitation, we also uploaded some GIFs of the {\tool} testing process on our website\textsuperscript{\ref{github}}, which can help understand the performance of the {\tool}.

However, {\tool} also faces limitations in security-sensitive contexts, particularly financial transaction scenarios requiring manual input like security PINs. Such scenarios often involve interactions that cannot be automated easily due to inherent security constraints, leading to test execution failures. Addressing these limitations represents an important direction for future improvements, emphasizing the need for enhanced handling of human-in-the-loop.

\subsection{\textbf{Ablation Study (RQ2)}}
\label{sec_results_RQ2}
Table \ref{tab:RQ2-1} presents the performance of {\tool} and two variant configurations designed to evaluate the contribution of different modules. Specifically, for \textit{{\tool} w/o Knowledge Extraction}, we remove the retrieval process for relevant historical inter-app test cases and replace it with a random selection strategy. For \textit{{\tool} w/o Memory Implanting}, we remove the global and local memory mechanisms, instead adopting a traditional RAG approach that directly inputs knowledge text into the model without maintaining structured history contexts.

The \textit{Memory Implanting} module demonstrates the greatest impact. Without it, page coverage, action coverage, and EM accuracy drop significantly by 48.8\% (0.84 vs. 0.43), 48.2\% (0.85 vs. 0.44), and 67.1\% (0.70 vs. 0.23). This result emphasizes that structured global and local memory contexts greatly enhance the model's reasoning capability and testing efficiency. Similarly, removing the \textit{Knowledge Extraction} module also leads to notable performance degradation, with page coverage, action coverage, and EM accuracy decreasing by 41.7\% (0.84 vs. 0.49), 40.0\% (0.85 vs. 0.51), and 58.6\% (0.70 vs. 0.29), and execution time increasing by 59.2\% (7.1 vs. 11.3 min). Overall, the ablation results confirm that both modules are crucial, with Memory Implanting having the largest effect. 
%

\begin{table}[htb]
\vspace{-0.05in}
\renewcommand\arraystretch{0.9} 
\caption{Contribution of different modules. (RQ2)}
\vspace{-0.1in}
\label{tab:RQ2-1}
\centering
\footnotesize
\begin{tabular}{p{2.8cm}<{\centering} | p{0.8cm}<{\centering} | p{0.8cm}<{\centering} || p{0.8cm}<{\centering} | p{0.8cm}<{\centering}}
\toprule
\textbf{Module} & \textbf{Page} & \textbf{Action} & \textbf{EM} & \textbf{Time} \\
\midrule
\textbf{{\tool}} & \textbf{0.84} & \textbf{0.85} & \textbf{0.70} & \textbf{7.1} \\
\midrule
\textit{w/o Knowledge Extraction} & 0.49 & 0.51 & 0.29 & 11.3 \\
\textit{w/o Memory Implanting} & 0.43 & 0.44 & 0.23 & 13.7 \\
\bottomrule
\end{tabular}
\vspace{-0.1in}
\end{table}

\textit{w/o Visual Encoding} and \textit{w/o Textual Encoding} uses only text or visual information. \textit{w/o Global Memory} provides historical knowledge but without structured global memory. \textit{w/o Local Memory} removes execution-tracking history.
\textit{w/o GUI Page Annotation} uses UI component text for similarity matching. \textit{w/o Monitor} removes feedback-based test path correction.

The results show that removing any sub-module negatively impacts performance, confirming the effectiveness of {\tool}. The most performance drop is removing \textit{Global Memory}, which leads to a 60.0\% drop in EM accuracy (0.70 vs. 0.28), a 41.7\% drop in page coverage (0.84 vs. 0.49) and an 84.5\% increase in execution time (7.1 vs. 13.1). This confirms that structured memory is essential for maintaining test path consistency. Similarly, removing local memory results in a 52.9\% drop in EM accuracy. For encoding mechanisms, removing visual encoding (using only text) reduces EM by 30.0\%, while removing textual encoding (using only visuals) leads to a 35.7\% drop (0.70 vs. 0.45). This indicates that both modalities are complementary and multimodal retrieval significantly enhances accuracy.
Removing GUI page annotation or monitoring results in similar performance degradation patterns. These results show that structured UI annotations and execution monitoring are critical for maintaining test path reliability.

\begin{table}[htb]
\vspace{-0.05in}
\renewcommand\arraystretch{0.9} 
\caption{Contribution of different sub-modules. (RQ2)}
\vspace{-0.1in}
\label{tab:RQ2-2}
\centering
\footnotesize
\begin{tabular}{p{2.8cm}<{\centering} | p{0.8cm}<{\centering} | p{0.8cm}<{\centering} || p{0.8cm}<{\centering} | p{0.8cm}<{\centering}}
\toprule
\textbf{Module} & \textbf{Page} & \textbf{Action} & \textbf{EM} & \textbf{Time} \\
\midrule
\textbf{{\tool}} & \textbf{0.84} & \textbf{0.85} & \textbf{0.70} & \textbf{7.1} \\
\midrule
\textit{w/o Visual encoding} & 0.64 & 0.64 & 0.49 & 11.1 \\
\textit{w/o Textual encoding} & 0.61 & 0.62 & 0.45 & 11.9 \\
\textit{w/o Re-ranking } & 0.67 & 0.69 & 0.53 & 9.7 \\
\midrule
\textit{w/o Global memory } & 0.49 & 0.50 & 0.28 & 13.1 \\
\textit{w/o Local memory } & 0.53 & 0.55 & 0.33 & 12.9\\
\midrule
\textit{w/o GUI page annotation} & 0.57 & 0.59 & 0.42 & 12.5 \\
\textit{w/o Monitor } & 0.51 & 0.52 & 0.42 & 10.8\\
\bottomrule
\end{tabular}
\vspace{-0.1in}
\end{table}

\subsection{\textbf{Usefulness Evaluation (RQ3)}}
\label{sec_results_RQ3}
Based on the results of RQ1 in Section \ref{sec_results_RQ1}, we first automate the running of all baseline tools to obtain test scripts that reach inter-app functionality pages. Then, we use inter-app functionality as a starting point to run {\tool} and baselines. We select the baselines with the best bug detection performance in each category (Time-Machine, ComboDroid, APE+QT, Humanoid, VisionDroid) to run these 180 apps. {\tool} and baseline approaches set the same running time, with each app running for 20 minutes.

\begin{table}[htb]
\vspace{-0.05in}
\renewcommand\arraystretch{0.9} 
\caption{Information of the fixed bugs. (RQ3)}
\vspace{-0.1in}
\label{tab:RQ3}
\centering
\scriptsize
\begin{tabular}{p{0.2cm}<{\centering} | p{1.1cm}<{\centering} | p{0.8cm}<{\centering} | p{0.5cm}<{\centering} | p{0.7cm}<{\centering} | p{0.3cm}<{\centering} | p{0.3cm}<{\centering} | p{0.4cm}<{\centering} | p{0.3cm}<{\centering} | p{0.3cm}<{\centering}}
\toprule
\textbf{ID} & \textbf{App name} & \textbf{Category} & \textbf{Down} & \textbf{Version} & \textbf{TM} & \textbf{Co} & \textbf{A+Q} & \textbf{Hu} & \textbf{Vis}\\
 \midrule
1 & Agoda & Travel  & 50M+ & 13.8.0 &  &  &  &  & \\
2 & Strava & Health & 50M+ & 10.3 &  &  &  &  & \\
3 & ShortMax  & Enter & 50M+ & 2.0.9 &  &  &  &  & $\bigstar$\\
4 & Wattpad  & Book & 50M+ & 11.2.0 &  &  &  &  & \\
5 & BeautyCam & Photo & 50M+ & 12.5.35 &  & $\bigstar$ &  & $\bigstar$ & $\bigstar$\\
6 & Yelp & Food & 50M+ & 25.11 &  &  &  &  & \\
7 & maxim  & Map & 50M+ & 11.2 &  &  &  &  & \\
8 & Cheapflights & Travel  & 10M+ & 224.1 & $\bigstar$ &  &  & $\bigstar$ & \\
9 & KAYAK & Travel  & 10M+ & 225.2 &  &  &  &  & \\
10 & SimpleCalen & Product & 10M+ & 6.1.0 &  &  &  &  & \\
11 & Easy Notes & Product & 10M+ & 1.2.98 &  &  &  &  & \\
12 & HelloTalk  & Education & 10M+ & 6.0.6 &  &  & $\bigstar$ &  & $\bigstar$\\
13 & MMEBudget & Finance & 10M+ & 4.9.27  &  &  &  &  & \\
14 & MMWbO & Health & 10M+ & 25.2.0 &  &  &  &  & \\
15 & ASICS  & Health & 10M+ & 15.23 &  &  & $\bigstar$ & $\bigstar$ & $\bigstar$\\
16 & SportsTracker & Health & 10M+ & 5.0.1 &  &  &  &  & \\
17 & Deliveroo & Food & 10M+ & 3.215 &  & $\bigstar$ &  &  & \\
18 & Webex & Business & 10M+ & 45.2.0 &  &  &  &  & \\
19 & PinterestLite & Social & 10M+ & 1.8.0 & $\bigstar$ &  &  &  & $\bigstar$\\
20 & KiKUU & Shop & 10M+ & 30.1.6 &  &  &  &  & \\
21 & MEXC & Finance & 5M+ & 9.2.1 &  &  &  &  & \\
22 & Gate.io & Finance & 5M+ & 6.52.1 &  &  &  &  & \\
23 & Sketchbook & Art & 5M+ & 6.10.0 &  & $\bigstar$ &  &  & $\bigstar$\\
24 & Cash Book & Business & 5M+ & 164 &  &  &  &  & \\
25 & Manta & Book & 5M+ & 25.3 &  &  &  &  & \\
26 & HighSpeedR & Travel  & 1M+ & 1.3.5 &  &  &  &  & \\
27 & MTR  & Travel  & 1M+ & 2.2.1 &  &  &  &  & \\
28 & 9Weather & Weather & 1M+ & 1.134.1 &  &  &  &  & \\
29 & HungryPanda & Food & 1M+ & 8.55.6 &  &  &  &  & \\
30 & Cisco  & Commun & 1M+ & 15.0.4 &  &  &  &  & \\
31 & BEA  & Finance & 1M+ & 10.0.1 &  &  &  &  & \\
\bottomrule

\end{tabular}
\vspace{-0.1in}
\end{table}

For the 180 apps, {\tool} detects 83 crash bugs of inter-app functionality in 63 apps, of which 43 bugs in 41 apps are never discovered before. 
Furthermore, as shown in Table \ref{tab:RQ3} only 6 of these new bugs are detected by the best baseline VisionDroid, and the bugs detected by these baselines are all subsets of {\tool}.
We submit these 43 bugs to developers, and 31 of them are fixed and 12 are confirmed, none of them are rejected. 
This further indicates the effectiveness of {\tool} in bug detection.
Due to space limit, Table \ref{tab:RQ3} presents a part of fixed bugs, and the full lists can be found on our website\textsuperscript{\ref{github}}.
We also collect feedback from developers regarding the bugs we submitted. ``\textit{Thanks for helping us test the functions of these multiple apps. We didn't notice these bugs before.}''.

To further evaluate the effectiveness of integrating {\tool} with automated testing tools, we also integrate {\tool} with these 5 tools and run them on the 31 apps listed in Table \ref{tab:RQ3}. We are divided into two groups, tools integrate {\tool} and tools without {\tool}. The experimental results show that Time-Machine, ComboDroid, APE+QT, Humanoid and VisionDroid integrate {\tool} detect 11, 13, 14, 19, and 23 bugs respectively. Time-Machine, ComboDroid, APE+QT, Humanoid and VisionDroid without {\tool} only detect 2, 3, 2, 3, and 6 bugs respectively. 
We check the bugs that 5 tools don't detect, mainly due to their own limitations that prevent them from accessing pages with inter-app functionality. The detailed experimental results in our website\textsuperscript{\ref{github}} also demonstrate the effectiveness of {\tool}.

\section{Discussion}
\label{sec_discussion}

\subsection{Advantages over LLM-based GUI Agents}  
The third module of {\tool} (path generation) is closely related to LLM-based GUI automation techniques, such as AppAgent~\cite{zhang2023appagent}, MobileAgent~\cite{wang2024mobile}, AutoDroid~\cite{wen2024autodroid}, DroidBot-GPT~\cite{wen2023droidbot}, MobA~\cite{Zhu2024MobAMM}, and MobileExperts~\cite{zhang2024mobileexperts}. These methods generate GUI interaction sequences autonomously based on task descriptions. However, {\tool} without predefined task descriptions, relying instead on historical inter-app knowledge to infer appropriate test paths. To ensure a fair comparison, we manually create task descriptions for each functionality in our testing dataset using the structured knowledge extraction approach from Section \ref{subsec_cross_app_knowledge_base}. These descriptions are then provided as input to each LLM-based GUI automation method, which generates test paths accordingly. 

\begin{table}[htb]
\vspace{-0.05in}
\renewcommand\arraystretch{1} 
\caption{Performance of different GUI agent methods.}
\vspace{-0.05in}
\label{tab:RQ-diss}
\centering
\footnotesize
\begin{tabular}{p{0.7cm}<{\centering} | p{0.6cm}<{\centering} | p{0.6cm}<{\centering} | p{0.7cm}<{\centering}  | p{0.6cm}<{\centering} | p{0.6cm}<{\centering} | p{0.4cm}<{\centering}  || p{1.1cm}<{\centering}}
\toprule

\textbf{Metric} & \textbf{AppA} & \textbf{MA} & \textbf{AutoD} & \textbf{DGPT} & \textbf{MobA} & \textbf{ME} & \textbf{{\tool}} \\

 \midrule
\textbf{Page} & 0.45 & 0.47 & 0.41 & 0.42 & 0.44 & 0.39 & \textbf{0.84} \\
\textbf{Action} & 0.45  & 0.48  & 0.41  & 0.43  & 0.44  & 0.39  & \textbf{0.85} \\
\textbf{EM} & 0.24  & 0.29  & 0.20  & 0.22  & 0.22  & 0.19  & \textbf{0.70} \\
\bottomrule
\end{tabular}
\scriptsize
\textbf{\textit{Notes:}} ``AppA'' is AppAgent, ``MA'' is MobileAgent, ``AutoD'' is AutoDroid,  ``DGPT'' is Droidbot-GPT, ``ME'' is MobileExperts, ``Page'' is average page coverage, ``Action'' is average action coverage and ``EM'' is extract match accuracy.
\vspace{-0.1in}
\end{table}

As shown in Table \ref{tab:RQ-diss}, {\tool} achieves 79.3\% higher page coverage, 77.1\% higher action coverage, and 141.4\% higher EM accuracy than the best baseline (MobileAgent). These results indicate that {\tool} generates test paths that better align with the expected execution sequences of cross-app functionalities. Memory implanting enhances contextual awareness, preventing looping errors commonly observed in existing methods. The monitoring mechanism ensures execution robustness, allowing {\tool} to detect and correct deviations in test execution. These results confirm {\tool}'s effectiveness in cross-app GUI testing.

\subsection{Threats of Validity}
\label{subsec_Validity}
The first threat relates to the potential overlap between the apps in the LLM's training data and those used in experiments. Since LLMs are trained on large-scale datasets, including open-source repositories, some of the app may have been seen during training, potentially influencing the results. To mitigate this threat, we specifically selected apps that were updated after May 2024 for RQ3. This ensures that the apps are new and unseen by the LLM, providing a more robust evaluation of {\tool}.
The second threat is hallucination in LLMs. We implement several strategies to mitigate their occurrence and ensure robustness: Prompts are designed to guide the LLM with contextual information. The memory module tracks tested paths and prevents redundant or unrealistic steps by validating LLM outputs against the GUI structure. 
Despite these mitigation strategies, hallucinations may still occur. We also design pre-defined recovery rules that automatically correct non-executable actions.
\section{Related Work}
\label{sec_related}
\textbf{Automated GUI testing.} Mobile app quality assurance has been a challenge in software engineering~\cite{xie2007designing,liu2022Guided,liu2020owl,liu2022Nighthawk}.
Monkey~\cite{Monkey} is the popular random-based automated GUI testing tool, which emits pseudo-random streams of UI events and some system events. 
To improve the test coverage, researchers propose model-based~\cite{mirzaei2016reducing,yang2018static,yang2013grey,zeng2016automated,mao2016sapienz,su2017guided,dong2020time,gu2019practical,wang2020combodroid,liu2023ex} automated GUI testing methods, design corresponding models through the research and analysis of large-scale apps. 
These methods incorporate structural information from the app, but still fail to understand the semantics of the app's GUI elements.
Researchers further proposed human-like testing strategies and designed learning-based~\cite{li2019humanoid,pan2020reinforcement} automated GUI testing methods. 
Several methods are proposed using LLMs~\cite{liu2022fill,liu2024make,hu2024auitestagent} to generate GUI actions. 
However, they are designed to target single-app testing. This paper aims to design an approach that improves the performance of inter-app functionality testing.

\textbf{LLM for Software Testing.} Using LLMs to enhance software engineering has become a prominent research area~\cite{23a3testTestGeneration,25adaptiveTestGeneration,63chatUniTest,66generatingUnitTests,64noUnitTest,39assertStatements,54explainableDebugging,wang2024software,liu2024make,liu2024vision,liu2024unblind}.
In software testing, LLMFuzz~\cite{deng2022fuzzing} used LLMs to generate input programs for fuzzing Deep Learning libraries. Dakhel et al.~\cite{dakhel2024effective} developed a method to enhance LLM-generated test cases with mutation testing. Chen et al.~\cite{chen2024chatunitest} proposed ChatUniTest, an LLM-based unit test generation framework. Yu et al.~\cite{yu2023llm} utilize LLMs for generating mobile app test scripts, addressing limitations in current methods. 
Schafer et al.~\cite{schafer2023empirical} conducted a large-scale evaluation of LLMs for automated unit test generation. 
Lemieux et al. \cite{lemieux2022codamosa} leveraged LLM in escaping the coverage plateaus in test generation.
Kang et al. \cite{kang2023large} explored the LLM-based bug reproduction. 
Different from its sole focus on test case generation, {\tool} is a complete inter-app functionality testing tool. 

\textbf{LLM-based Mobile GUI Agent.}
LLM-based GUI agents have advanced mobile task automation~\cite{wang2024mobile,wang2024mobilev2,li2024appagent} by integrating multimodal perception, structured reasoning, and adaptive planning. AppAgent~\cite{zhang2023appagent} utilizes GPT-4V for direct GUI interaction via screenshots and XML parsing.
Language-driven agents such as VisionTasker~\cite{song2024visiontasker} and DroidBot-GPT~\cite{wen2023droidbot} translate GUI states into structured text, enabling LLMs to generate action sequences without app-specific modifications. To improve task planning, CoCo-Agent~\cite{ma2024coco} decomposes actions using event perception. AutoDroid~\cite{wen2024autodroid} optimizes efficiency by integrating memory-based GUI representations, and MobileGPT~\cite{lee2024mobilegpt} adopts hierarchical memory for structured task decomposition. Unlike existing methods that focus primarily on single-app GUI automation, {\tool} enhances the inter-app testing ability of LLMs through memory implantation.

\section{Conclusion}
\label{sec_conclusion}
Inter-app functionality plays a crucial role in modern software ecosystems, yet its automated testing remains a significant challenge due to the dynamic nature of app interactions and the lack of explicit semantic links between UI elements across different apps. This paper proposes {\tool}, a novel automated GUI testing approach that enhances inter-app testing by implanting conversational memory into LLM-based testing processes. 
Our evaluation of 100 inter-app functionalities demonstrates that {\tool} outperforms baselines in page coverage, action coverage, and exact match accuracy. 
Furthermore, its effectiveness in real-world scenarios is validated by the detection of 43 new crash bugs.

In future work, we plan to extend {\tool} to more complex cross-platform environments, ensuring robust testing capabilities for interconnected ecosystems beyond mobile apps.


\begin{acks}
This work was supported by the National Natural Science Foundation
of China Grant No. 62232016, 62402483, 62072442, 62402484,
Major Program of ISCAS Grant No. ISCAS-ZD-202401 and ISCAS-ZD-202302, Innovation
Team 2024 ISCAS (No. 2024-66), Basic Research Program of ISCAS Grant No. ISCAS-JCZD-202304.
\end{acks}

\bibliographystyle{ACM-Reference-Format}
\bibliography{reference}

@misc{gpt4o,
  title={GPT-4-o},
   howpublished = {\url{https://platform.openai.com/docs/models/gpt-4-turbo-and-gpt-4}},
   year = {2025}
}

@inproceedings{mao2016sapienz,
  title={Sapienz: Multi-objective automated testing for Android applications},
  author={Mao, Ke and Harman, Mark and Jia, Yue},
  booktitle={Proceedings of the 25th International Symposium on Software Testing and Analysis},
  pages={94--105},
  year={2016}
}

@inproceedings{zeng2016automated,
  title={Automated test input generation for android: Are we really there yet in an industrial case?},
  author={Zeng, Xia and Li, Dengfeng and Zheng, Wujie and Xia, Fan and Deng, Yuetang and Lam, Wing and Yang, Wei and Xie, Tao},
  booktitle={Proceedings of the 2016 24th ACM SIGSOFT International Symposium on Foundations of Software Engineering},
  pages={987--992},
  year={2016}
}

@inproceedings{mirzaei2016reducing,
  title={Reducing combinatorics in GUI testing of android applications},
  author={Mirzaei, Nariman and Garcia, Joshua and Bagheri, Hamid and Sadeghi, Alireza and Malek, Sam},
  booktitle={2016 IEEE/ACM 38th International Conference on Software Engineering (ICSE)},
  pages={559--570},
  year={2016},
  organization={IEEE}
}

@article{yang2018static,
  title={Static window transition graphs for Android},
  author={Yang, Shengqian and Wu, Haowei and Zhang, Hailong and Wang, Yan and Swaminathan, Chandrasekar and Yan, Dacong and Rountev, Atanas},
  journal={Automated Software Engineering},
  volume={25},
  number={4},
  pages={833--873},
  year={2018},
  publisher={Springer}
}

@inproceedings{yang2013grey,
  title={A grey-box approach for automated GUI-model generation of mobile applications},
  author={Yang, Wei and Prasad, Mukul R and Xie, Tao},
  booktitle={International Conference on Fundamental Approaches to Software Engineering},
  pages={250--265},
  year={2013},
  organization={Springer}
}

@misc{Monkey,
  title={Ui/application exerciser monkey},
  author={Developers, Android},
  year={2012}
}

@inproceedings{li2017droidbot,
  title={Droidbot: a lightweight ui-guided test input generator for android},
  author={Li, Yuanchun and Yang, Ziyue and Guo, Yao and Chen, Xiangqun},
  booktitle={2017 IEEE/ACM 39th International Conference on Software Engineering Companion (ICSE-C)},
  pages={23--26},
  year={2017},
  organization={IEEE}
}

@inproceedings{li2019humanoid,
  title={Humanoid: a deep learning-based approach to automated black-box Android app testing},
  author={Li, Yuanchun and Yang, Ziyue and Guo, Yao and Chen, Xiangqun},
  booktitle={2019 34th IEEE/ACM International Conference on Automated Software Engineering (ASE)},
  pages={1070--1073},
  year={2019},
  organization={IEEE}
}

@inproceedings{su2017guided,
	title={Guided, stochastic model-based GUI testing of Android apps},
	author={Su, Ting and Meng, Guozhu and Chen, Yuting and Wu, Ke and Yang, Weiming and Yao, Yao and Pu, Geguang and Liu, Yang and Su, Zhendong},
	booktitle={Proceedings of the 2017 11th Joint Meeting on Foundations of Software Engineering},
	pages={245--256},
	year={2017}
}

@Misc{Adb,
    title = {Android Debug Bridge (adb)},
	howpublished = {\url{https://developer.android.com/studio/command-line/adb}},	
	year={2020},	
}

@inproceedings{gu2019practical,
  title={Practical GUI testing of Android applications via model abstraction and refinement},
  author={Gu, Tianxiao and Sun, Chengnian and Ma, Xiaoxing and Cao, Chun and Xu, Chang and Yao, Yuan and Zhang, Qirun and Lu, Jian and Su, Zhendong},
  booktitle={2019 IEEE/ACM 41st International Conference on Software Engineering (ICSE)},
  pages={269--280},
  year={2019},
  organization={IEEE}
}

@inproceedings{liu2022Guided,
  title={Guided Bug Crush: Assist Manual GUI Testing of Android Apps via Hint Moves},
  author={Liu, Zhe and Chen, Chunyang and Wang, Junjie and Wang, Qing},
  booktitle={CHI 2022},
  url={https://doi.org/10.1145/3491102.3501903},
  doi={10.1145/3491102.3501903},
  year={2022}
}

@inproceedings{cai2020fastbot,
  title={Fastbot: A Multi-Agent Model-Based Test Generation System Beijing Bytedance Network Technology Co., Ltd.},
  author={Cai, Tianqin and Zhang, Zhao and Yang, Ping},
  booktitle={Proceedings of the IEEE/ACM 1st International Conference on Automation of Software Test},
  pages={93--96},
  year={2020}
}

@inproceedings{pan2020reinforcement,
  title={Reinforcement learning based curiosity-driven testing of Android applications},
  author={Pan, Minxue and Huang, An and Wang, Guoxin and Zhang, Tian and Li, Xuandong},
  booktitle={Proceedings of the 29th ACM SIGSOFT International Symposium on Software Testing and Analysis},
  pages={153--164},
  year={2020}
}

@inproceedings{wang2021infrastructure,
  title={An infrastructure approach to improving effectiveness of Android UI testing tools},
  author={Wang, Wenyu and Lam, Wing and Xie, Tao},
  booktitle={Proceedings of the 30th ACM SIGSOFT International Symposium on Software Testing and Analysis},
  pages={165--176},
  year={2021}
}

@article{seaman1999qualitative,
  title={Qualitative methods in empirical studies of software engineering},
  author={Seaman, Carolyn B.},
  journal={IEEE Transactions on software engineering},
  volume={25},
  number={4},
  pages={557--572},
  year={1999},
  publisher={IEEE}
}

@inproceedings{wang2020combodroid,
  title={Combodroid: generating high-quality test inputs for android apps via use case combinations},
  author={Wang, Jue and Jiang, Yanyan and Xu, Chang and Cao, Chun and Ma, Xiaoxing and Lu, Jian},
  booktitle={ICSE},
  pages={469--480},
  year={2020}
}

@inproceedings{dong2020time,
  title={Time-travel testing of android apps},
  author={Dong, Zhen and B{\"o}hme, Marcel and Cojocaru, Lucia and Roychoudhury, Abhik},
  booktitle={2020 IEEE/ACM 42nd International Conference on Software Engineering (ICSE)},
  pages={481--492},
  year={2020},
  organization={IEEE}
}

@inproceedings{su2021benchmarking,
  title={Benchmarking automated GUI testing for Android against real-world bugs},
  author={Su, Ting and Wang, Jue and Su, Zhendong},
  booktitle={Proceedings of the 29th ACM Joint Meeting on European Software Engineering Conference and Symposium on the Foundations of Software Engineering},
  pages={119--130},
  year={2021}
}

@inproceedings{zheng2017automated,
  title={Automated test input generation for android: Towards getting there in an industrial case},
  author={Zheng, Haibing and Li, Dengfeng and Liang, Beihai and Zeng, Xia and Zheng, Wujie and Deng, Yuetang and Lam, Wing and Yang, Wei and Xie, Tao},
  booktitle={2017 IEEE/ACM 39th International Conference on Software Engineering: Software Engineering in Practice Track (ICSE-SEIP)},
  pages={253--262},
  year={2017},
  organization={IEEE}
}

@inproceedings{wang2021vet,
  title={Vet: identifying and avoiding UI exploration tarpits},
  author={Wang, Wenyu and Yang, Wei and Xu, Tianyin and Xie, Tao},
  booktitle={FSE},
  pages={83--94},
  year={2021}
}

@inproceedings{fan2018large,
  title={Large-scale analysis of framework-specific exceptions in android apps},
  author={Fan, Lingling and Su, Ting and Chen, Sen and Meng, Guozhu and Liu, Yang and Xu, Lihua and Pu, Geguang and Su, Zhendong},
  booktitle={2018 IEEE/ACM 40th International Conference on Software Engineering (ICSE)},
  pages={408--419},
  year={2018},
  organization={IEEE}
}

@book{spencer2009card,
  title={Card sorting: Designing usable categories},
  author={Spencer, Donna},
  year={2009},
  publisher={Rosenfeld Media}
}

@Misc{uiautomator,
  title={Python wrapper of Android uiautomator test tool.},
  author={UIAutomator},
  howpublished = {\url{https://github.
com/xiaocong/uiautomator}},	
  year={2021}
}

@article{xie2007designing,
  title={Designing and comparing automated test oracles for GUI-based software applications},
  author={Xie, Qing and Memon, Atif M},
  journal={ACM Transactions on Software Engineering and Methodology (TOSEM)},
  volume={16},
  number={1},
  pages={4--es},
  year={2007},
  publisher={ACM New York, NY, USA}
}

@inproceedings{liu2022Nighthawk,
  title={Nighthawk: Fully Automated Localizing UI Display Issues via Visual Understanding},
  author={Liu, Zhe and Chen, Chunyang and Wang, Junjie and Huang, Yuekai and Hu, Jun and Wang, Qing},
  journal={IEEE Transactions on Software Engineering},
  pages={1--16},
  year={2022},
  doi={10.1109/TSE.2022.3150876},
  publisher={IEEE}
}

@inproceedings{liu2023fill,
  title={Fill in the blank: Context-aware automated text input generation for mobile gui testing},
  author={Liu, Zhe and Chen, Chunyang and Wang, Junjie and Che, Xing and Huang, Yuekai and Hu, Jun and Wang, Qing},
  booktitle={2023 IEEE/ACM 45th International Conference on Software Engineering (ICSE)},
  pages={1355--1367},
  year={2023},
  organization={IEEE}
}

@Misc{github,
        title={GitHub},
	howpublished = {\url{https://github.com/}},	
	year={2024},	
}

@Misc{pyvbox,
    title = {pyvbox},
	howpublished = {https://pypi.org/project/pyvbox/},	
	year={2023},	
}

@inproceedings{wen2024autodroid,
  title={AutoDroid: LLM-powered Task Automation in Android},
  author={Wen, Hao and Li, Yuanchun and Liu, Guohong and Zhao, Shanhui and Yu, Tao and Li, Toby Jia-Jun and Jiang, Shiqi and Liu, Yunhao and Zhang, Yaqin and Liu, Yunxin},
  booktitle={Proceedings of the 30th Annual International Conference on Mobile Computing and Networking},
  pages={543--557},
  year={2024}
}

@inproceedings{liu2023ex,
  title={Ex pede Herculem: Augmenting Activity Transition Graph for Apps via Graph Convolution Network},
  author={Liu, Zhe and Chen, Chunyang and Wang, Junjie and Su, Yuhui and Huang, Yuekai and Hu, Jun and Wang, Qing},
  booktitle={2023 IEEE/ACM 45th International Conference on Software Engineering (ICSE)},
  pages={1983--1995},
  year={2023},
  organization={IEEE}
}

@inproceedings{liu2020owl,
  title={Owl Eyes: Spotting UI Display Issues via Visual Understanding},
  author={Liu, Zhe and Chen, Chunyang and Wang, Junjie and Huang, Yuekai and Hu, Jun and Wang, Qing},
  booktitle={ASE},
  year={2020},
  url= {https://doi.org/10.1145/3324884.3416547},
  organization={IEEE}
}

@inproceedings{lv2022fastbot2,
  title={Fastbot2: Reusable Automated Model-based GUI Testing for Android Enhanced by Reinforcement Learning},
  author={Lv, Zhengwei and Peng, Chao and Zhang, Zhao and Su, Ting and Liu, Kai and Yang, Ping},
  booktitle={ICSE},
  year={2022}
}

@article{deng2022fuzzing,
  title={Fuzzing Deep-Learning Libraries via Large Language Models},
  author={Deng, Yinlin and Xia, Chunqiu Steven and Peng, Haoran and Yang, Chenyuan and Zhang, Lingming},
  journal={arXiv preprint arXiv:2212.14834},
  year={2022}
}

@article{kang2023large,
  author       = {Sungmin Kang and
                  Juyeon Yoon and
                  Shin Yoo},
  title        = {Large Language Models are Few-shot Testers: Exploring LLM-based General
                  Bug Reproduction},
  journal      = {CoRR},
  volume       = {abs/2209.11515},
  year         = {2022}
}

@article{lemieux2022codamosa,
  title={CODAMOSA: Escaping coverage plateaus in test generation with pre-trained large language models},
  author={Lemieux, Caroline and Inala, Jeevana Priya and Lahiri, Shuvendu K and Sen, Siddhartha},
  booktitle={International conference on software engineering (ICSE)},
  year={2023}
}

@inproceedings{liu2022fill,
  author       = {Zhe Liu and
                  Chunyang Chen and
                  Junjie Wang and
                  Xing Che and
                  Yuekai Huang and
                  Jun Hu and
                  Qing Wang},
  title        = {Fill in the Blank: Context-aware Automated Text Input Generation for
                  Mobile {GUI} Testing},
  booktitle      = {ICSE},
  year         = {2023}
}

@article{23a3testTestGeneration,
  title={A3Test: Assertion-Augmented Automated Test Case Generation},
  author={Alagarsamy, Saranya and Tantithamthavorn, Chakkrit and Aleti, Aldeida},
  journal={arXiv preprint arXiv:2302.10352},
  year={2023}
}

@article{25adaptiveTestGeneration,
  title={Adaptive test generation using a large language model},
  author={Sch{\"a}fer, Max and Nadi, Sarah and Eghbali, Aryaz and Tip, Frank},
  journal={arXiv preprint arXiv:2302.06527},
  year={2023}
}

@article{63chatUniTest,
  title={ChatUniTest: a ChatGPT-based automated unit test generation tool},
  author={Xie, Zhuokui and Chen, Yinghao and Zhi, Chen and Deng, Shuiguang and Yin, Jianwei},
  journal={arXiv preprint arXiv:2305.04764},
  year={2023}
}

@article{66generatingUnitTests,
  title={Exploring the Effectiveness of Large Language Models in Generating Unit Tests},
  author={Siddiq, Mohammed Latif and Santos, Joanna and Tanvir, Ridwanul Hasan and Ulfat, Noshin and Rifat, Fahmid Al and Lopes, Vinicius Carvalho},
  journal={arXiv preprint arXiv:2305.00418},
  year={2023}
}

@article{64noUnitTest,
  title={No More Manual Tests? Evaluating and Improving ChatGPT for Unit Test Generation},
  author={Yuan, Zhiqiang and Lou, Yiling and Liu, Mingwei and Ding, Shiji and Wang, Kaixin and Chen, Yixuan and Peng, Xin},
  journal={arXiv preprint arXiv:2305.04207},
  year={2023}
}

@inproceedings{39assertStatements,
  title={Generating accurate assert statements for unit test cases using pretrained transformers},
  author={Tufano, Michele and Drain, Dawn and Svyatkovskiy, Alexey and Sundaresan, Neel},
  booktitle={Proceedings of the 3rd ACM/IEEE International Conference on Automation of Software Test},
  pages={54--64},
  year={2022}
}

@article{54explainableDebugging,
  title={Explainable Automated Debugging via Large Language Model-driven Scientific Debugging},
  author={Kang, Sungmin and Chen, Bei and Yoo, Shin and Lou, Jian-Guang},
  journal={arXiv preprint arXiv:2304.02195},
  year={2023}
}

@inproceedings{liu2024make,
  title={Make llm a testing expert: Bringing human-like interaction to mobile gui testing via functionality-aware decisions},
  author={Liu, Zhe and Chen, Chunyang and Wang, Junjie and Chen, Mengzhuo and Wu, Boyu and Che, Xing and Wang, Dandan and Wang, Qing},
  booktitle={Proceedings of the IEEE/ACM 46th International Conference on Software Engineering},
  pages={1--13},
  year={2024}
}

@article{wang2024mobile,
  title={Mobile-agent: Autonomous multi-modal mobile device agent with visual perception},
  author={Wang, Junyang and Xu, Haiyang and Ye, Jiabo and Yan, Ming and Shen, Weizhou and Zhang, Ji and Huang, Fei and Sang, Jitao},
  journal={arXiv preprint arXiv:2401.16158},
  year={2024}
}

@article{dakhel2024effective,
  title={Effective test generation using pre-trained large language models and mutation testing},
  author={Dakhel, Arghavan Moradi and Nikanjam, Amin and Majdinasab, Vahid and Khomh, Foutse and Desmarais, Michel C},
  journal={Information and Software Technology},
  volume={171},
  pages={107468},
  year={2024},
  publisher={Elsevier}
}

@inproceedings{chen2024chatunitest,
  title={Chatunitest: A framework for llm-based test generation},
  author={Chen, Yinghao and Hu, Zehao and Zhi, Chen and Han, Junxiao and Deng, Shuiguang and Yin, Jianwei},
  booktitle={Companion Proceedings of the 32nd ACM International Conference on the Foundations of Software Engineering},
  pages={572--576},
  year={2024}
}

@inproceedings{yu2023llm,
  title={Llm for test script generation and migration: Challenges, capabilities, and opportunities},
  author={Yu, Shengcheng and Fang, Chunrong and Ling, Yuchen and Wu, Chentian and Chen, Zhenyu},
  booktitle={2023 IEEE 23rd International Conference on Software Quality, Reliability, and Security (QRS)},
  pages={206--217},
  year={2023},
  organization={IEEE}
}

@article{schafer2023empirical,
  title={An empirical evaluation of using large language models for automated unit test generation},
  author={Sch{\"a}fer, Max and Nadi, Sarah and Eghbali, Aryaz and Tip, Frank},
  journal={IEEE Transactions on Software Engineering},
  year={2023},
  publisher={IEEE}
}

@article{wang2024software,
  title={Software testing with large language models: Survey, landscape, and vision},
  author={Wang, Junjie and Huang, Yuchao and Chen, Chunyang and Liu, Zhe and Wang, Song and Wang, Qing},
  journal={IEEE Transactions on Software Engineering},
  year={2024},
  publisher={IEEE}
}

@article{liu2024vision,
  title={Vision-driven automated mobile gui testing via multimodal large language model},
  author={Liu, Zhe and Li, Cheng and Chen, Chunyang and Wang, Junjie and Wu, Boyu and Wang, Yawen and Hu, Jun and Wang, Qing},
  journal={arXiv preprint arXiv:2407.03037},
  year={2024}
}

@inproceedings{liu2024unblind,
  title={Unblind Text Inputs: Predicting Hint-text of Text Input in Mobile Apps via LLM},
  author={Liu, Zhe and Chen, Chunyang and Wang, Junjie and Chen, Mengzhuo and Wu, Boyu and Huang, Yuekai and Hu, Jun and Wang, Qing},
  booktitle={Proceedings of the CHI Conference on Human Factors in Computing Systems},
  pages={1--20},
  year={2024}
}

@article{rawles2024androidinthewild,
  title={Androidinthewild: A large-scale dataset for android device control},
  author={Rawles, Christopher and Li, Alice and Rodriguez, Daniel and Riva, Oriana and Lillicrap, Timothy},
  journal={Advances in Neural Information Processing Systems},
  volume={36},
  year={2024}
}

@article{yoon2023autonomous,
  title={Autonomous large language model agents enabling intent-driven mobile gui testing},
  author={Yoon, Juyeon and Feldt, Robert and Yoo, Shin},
  journal={arXiv preprint arXiv:2311.08649},
  year={2023}
}

@article{hu2024auitestagent,
  title={Auitestagent: Automatic requirements oriented gui function testing},
  author={Hu, Yongxiang and Wang, Xuan and Wang, Yingchuan and Zhang, Yu and Guo, Shiyu and Chen, Chaoyi and Wang, Xin and Zhou, Yangfan},
  journal={arXiv preprint arXiv:2407.09018},
  year={2024}
}

@incollection{kansal2024chains,
  title={Chains, Tools and Agents},
  author={Kansal, Aarushi},
  booktitle={Building Generative AI-Powered Apps: A Hands-on Guide for Developers},
  pages={41--57},
  year={2024},
  publisher={Springer}
}

@article{pan2024conv,
  title={Conv-coa: Improving open-domain question answering in large language models via conversational chain-of-action},
  author={Pan, Zhenyu and Luo, Haozheng and Li, Manling and Liu, Han},
  journal={arXiv preprint arXiv:2405.17822},
  year={2024}
}

@inproceedings{han2024chain,
  title={Chain-of-interaction: Enhancing large language models for psychiatric behavior understanding by dyadic contexts},
  author={Han, Guangzeng and Liu, Weisi and Huang, Xiaolei and Borsari, Brian},
  booktitle={2024 IEEE 12th International Conference on Healthcare Informatics (ICHI)},
  pages={392--401},
  year={2024},
  organization={IEEE}
}

@article{zhang2024gme,
  title={GME: Improving Universal Multimodal Retrieval by Multimodal LLMs},
  author={Zhang, Xin and Zhang, Yanzhao and Xie, Wen and Li, Mingxin and Dai, Ziqi and Long, Dingkun and Xie, Pengjun and Zhang, Meishan and Li, Wenjie and Zhang, Min},
  journal={arXiv preprint arXiv:2412.16855},
  year={2024}
}

@article{zhang2023appagent,
  title={Appagent: Multimodal agents as smartphone users},
  author={Zhang, Chi and Yang, Zhao and Liu, Jiaxuan and Han, Yucheng and Chen, Xin and Huang, Zebiao and Fu, Bin and Yu, Gang},
  journal={arXiv preprint arXiv:2312.13771},
  year={2023}
}

@article{li2024appagent,
  title={Appagent v2: Advanced agent for flexible mobile interactions},
  author={Li, Yanda and Zhang, Chi and Yang, Wanqi and Fu, Bin and Cheng, Pei and Chen, Xin and Chen, Ling and Wei, Yunchao},
  journal={arXiv preprint arXiv:2408.11824},
  year={2024}
}

@article{wang2024mobilev2,
  title={Mobile-agent-v2: Mobile device operation assistant with effective navigation via multi-agent collaboration},
  author={Wang, Junyang and Xu, Haiyang and Jia, Haitao and Zhang, Xi and Yan, Ming and Shen, Weizhou and Zhang, Ji and Huang, Fei and Sang, Jitao},
  journal={arXiv preprint arXiv:2406.01014},
  year={2024}
}

@inproceedings{song2024visiontasker,
  title={Visiontasker: Mobile task automation using vision based ui understanding and llm task planning},
  author={Song, Yunpeng and Bian, Yiheng and Tang, Yongtao and Ma, Guiyu and Cai, Zhongmin},
  booktitle={Proceedings of the 37th Annual ACM Symposium on User Interface Software and Technology},
  pages={1--17},
  year={2024}
}

@article{sager2025ai,
  title={AI Agents for Computer Use: A Review of Instruction-based Computer Control, GUI Automation, and Operator Assistants},
  author={Sager, Pascal J and Meyer, Benjamin and Yan, Peng and von Wartburg-Kottler, Rebekka and Etaiwi, Layan and Enayati, Aref and Nobel, Gabriel and Abdulkadir, Ahmed and Grewe, Benjamin F and Stadelmann, Thilo},
  journal={arXiv preprint arXiv:2501.16150},
  year={2025}
}

@article{zhang2024large,
  title={Large language model-brained gui agents: A survey},
  author={Zhang, Chaoyun and He, Shilin and Qian, Jiaxu and Li, Bowen and Li, Liqun and Qin, Si and Kang, Yu and Ma, Minghua and Lin, Qingwei and Rajmohan, Saravan and others},
  journal={arXiv preprint arXiv:2411.18279},
  year={2024}
}

@article{wen2023droidbot,
  title={Droidbot-gpt: Gpt-powered ui automation for android},
  author={Wen, Hao and Wang, Hongming and Liu, Jiaxuan and Li, Yuanchun},
  journal={arXiv preprint arXiv:2304.07061},
  year={2023}
}

@article{ma2024coco,
  title={Coco-agent: A comprehensive cognitive mllm agent for smartphone gui automation},
  author={Ma, Xinbei and Zhang, Zhuosheng and Zhao, Hai},
  journal={arXiv preprint arXiv:2402.11941},
  year={2024}
}

@inproceedings{lee2024mobilegpt,
  title={Mobilegpt: Augmenting llm with human-like app memory for mobile task automation},
  author={Lee, Sunjae and Choi, Junyoung and Lee, Jungjae and Wasi, Munim Hasan and Choi, Hojun and Ko, Steve and Oh, Sangeun and Shin, Insik},
  booktitle={Proceedings of the 30th Annual International Conference on Mobile Computing and Networking},
  pages={1119--1133},
  year={2024}
}

@article{zhang2024mobileexperts,
  title={Mobileexperts: A dynamic tool-enabled agent team in mobile devices},
  author={Zhang, Jiayi and Zhao, Chuang and Zhao, Yihan and Yu, Zhaoyang and He, Ming and Fan, Jianping},
  journal={arXiv preprint arXiv:2407.03913},
  year={2024}
}

@inproceedings{Zhu2024MobAMM,
  title={MobA: Multifaceted Memory-Enhanced Adaptive Planning for Efficient Mobile Task Automation},
  author={Zichen Zhu and Hao Tang and Yansi Li and Kunyao Lan and Yixuan Jiang and Hao Zhou and Yixiao Wang and Situo Zhang and Liangtai Sun and Lu Chen and Kai Yu},
  year={2024},
  url={https://api.semanticscholar.org/CorpusID:273403776}
}

@book{loftus1988memory,
  title={Memory},
  author={Loftus, Elizabeth F},
  year={1988},
  publisher={Rowman \& Littlefield Publishers}
}

@article{garry1996imagination,
  title={Imagination inflation: Imagining a childhood event inflates confidence that it occurred},
  author={Garry, Maryanne and Manning, Charles G and Loftus, Elizabeth F and Sherman, Steven J},
  journal={Psychonomic bulletin \& review},
  volume={3},
  number={2},
  pages={208--214},
  year={1996},
  publisher={Springer}
}

@article{loftus1997creating,
  title={Creating false memories},
  author={Loftus, Elizabeth F},
  journal={Scientific American},
  volume={277},
  number={3},
  pages={70--75},
  year={1997},
  publisher={JSTOR}
}

@article{loftus1989misinformation,
  title={Misinformation and memory: the creation of new memories.},
  author={Loftus, Elizabeth F and Hoffman, Hunter G},
  journal={Journal of experimental psychology: General},
  volume={118},
  number={1},
  pages={100},
  year={1989},
  publisher={American Psychological Association}
}

@article{loftus1979malleability,
  title={The malleability of human memory: Information introduced after we view an incident can transform memory},
  author={Loftus, Elizabeth F},
  journal={American scientist},
  volume={67},
  number={3},
  pages={312--320},
  year={1979},
  publisher={JSTOR}
}

\end{document}